\documentclass[aps,physrev,reprint,floatfix,superscriptaddress,amsmath,amssymb,longbibliography]{revtex4-2}
\usepackage{graphicx}
\usepackage{bm}
\usepackage[hidelinks]{hyperref}
\newcommand{\Dt}{D_t}
\newcommand{\ii}{\mathrm{i}}
\newcommand{\tablemeaning}[1]{\(\vcenter{\hbox{\shortstack[l]{#1}}}\)}

\begin{document}
\title{Active Fluids with Renewal Regulated by Relative Signal Changes}
\author{Karsten Kruse}
\email{karsten.kruse@unige.ch}
\affiliation{Department of Biochemistry, University of Geneva, 1211 Geneva, Switzerland}
\affiliation{Department of Theoretical Physics, University of Geneva, 1211 Geneva, Switzerland}
\date{\today}
\begin{abstract}
Renewal in living materials can respond to changes in biochemical signals rather than to their instantaneous levels. We study an isotropic active fluid whose renewal rate responds to the material rate of relative signal change, with feedback from density onto the signal. This feedback can generate oscillations even when density and signal each relax in isolation. With contractility, a stationary density pattern and a standing wave can both be stable at the same parameters on a one-dimensional periodic domain. Near onset, amplitude equations attribute this bistability to mutual suppression of the two modes. Comparing fractional-rate sensing with renewal controlled by the absolute rate of signal change, we find identical linear dispersion relations but shifted nonlinear stability boundaries that can select different stable patterns. How the response to a changing signal depends on its baseline level can therefore alter which patterns are stable without shifting their linear onset. 
\end{abstract}
\maketitle

\section{Introduction}
Living materials make use of internal chemical reactions to generate mechanical stress. The actin cytoskeleton, a dynamic network of protein filaments driving vital processes, provides a paradigmatic example. There, molecular motors convert chemical energy into mechanical work, generating flows that help cells change shape and move~\cite{Mayer:2010kt,Ruprecht.2015}. In a tissue, forces transmitted between cells allow this activity to extend coherently to scales much larger than a single cell and to contribute to morphogenesis. For instance, active stress patterns account for flows during fly gastrulation~\cite{Streichan.2018}. Hydrodynamic theories of active fluids have proven to be very useful for understanding how active stress generated within such materials leads to flows and spatiotemporal organization~\cite{Prost:2015ev}.

The constituents of living materials are continuously renewed. In the epidermis, cell division replenishes the basal layer as cells differentiate and leave it~\cite{Mesa.2018}. In the actin cytoskeleton, filaments assemble and disassemble, and their assembly kinetics shape the structure and mechanics of the cell cortex~\cite{Fritzsche:2016fx}. Renewal affects the dynamics of a material even when its mean density remains constant. In such a situation, it can allow stress to relax~\cite{Ranft.2010,McCall.2019}. In the mitotic spindle, which segregates chromosomes between the future daughter cells, filament turnover suppresses long-wavelength density fluctuations driven by motor-mediated sliding~\cite{Brugues:2014bp}. A more microscopic description suggests that sustained contractile stress in a filament-motor network depends on the relative rates of filament and cross-linker turnover~\cite{Hiraiwa:2016ku}. Mechanical conditions can in turn influence turnover~\cite{Irvine.2017}. For example, stretching an epithelium can stimulate cell division~\cite{Gudipaty.2017g9}.

Biochemical signaling provides a further way to organize renewal. Feedback between signaling and actin assembly can lead to polymerization waves~\cite{Michaud.2022}, whereas signal-dependent recruitment of myosin regulates cortical patterning~\cite{Nishikawa.2017}. At the tissue scale, traveling extracellular signal-regulated kinase (ERK) activity waves coordinate bone growth during zebrafish scale regeneration~\cite{Simone.2021}. Theoretical descriptions of excitable signaling account for spontaneous activity in amoeboid cells~\cite{Xiong:2010fb}, whereas feedback between actin filaments and their nucleators can generate waves of actin assembly~\cite{Ecker.2021}. A chemical species that enhances active stress can be advected by the resulting flow, giving rise to stationary patterns~\cite{Bois:2011kx}. If active flow transports regulators of assembly, localized stationary and time-dependent patterns can emerge~\cite{Barberi.2023,Barberi.2024b7}. In these descriptions of assembly, it is the local regulator level that enters the rate of production.

A signal can also convey information through how it changes over time. For example, the response to Wnt signaling in frog embryos has been related to the fold change of the intracellular protein $\beta$-catenin~\cite{Goentoro.2009}. Measurements of Decapentaplegic (Dpp) signaling and proliferation in the developing Drosophila wing and eye support a growth rule in which the signaling level experienced by a cell increases by a characteristic fraction over a cell cycle~\cite{Wartlick:2011by,Wartlick.2014}. In the corresponding temporal growth model, the local growth rate is proportional to $\dot{c}/c$, where $c$ is the signaling level and the dot denotes the derivative following the cell~\cite{Wartlick.2014}. A cell moving up a stationary signal gradient can thus experience an increase just as a cell at rest can in a signal that grows with time. In the developing fly wing, sensing fractional increases in Dpp signaling could allow cells at different positions to proliferate at similar rates despite experiencing different signal levels, provided the signaling profile scales with tissue size~\cite{Wartlick:2011by}. A subsequent model showed that coupling growth to the relative rate of signal change can also lead to growth arrest at a finite size for certain morphogen degradation kinetics~\cite{AguilarHidalgo.2018}.

Motivated by these observations, we study a contractile active fluid in which renewal responds to the fractional rate of signal change following the fluid, while material density feeds back on the signal dynamics. We first show that this feedback can generate oscillations even when density and signal each relax in isolation. Contractility shifts the oscillatory instability to a finite wavelength and introduces a competing stationary instability. Numerical solutions of the full equations in one dimension then reveal a regime in which a stationary density pattern and a standing wave are both stable at the same parameters on a finite periodic domain. Near the meeting point of their onset boundaries, amplitude equations show that this bistability results from mutual suppression of stationary and oscillatory order. Finally, comparing fractional-rate sensing with renewal controlled by the absolute rate of signal change, we find identical linear dispersion relations but different nonlinear pattern selection.

\section{An active fluid with renewal regulated by signal changes}
\label{sec:system}
In this section, we introduce a hydrodynamic description of a renewing active fluid in which renewal is regulated by changes of a signal. We first formulate a fractional-rate law of renewal. We then place this law in a broader class of rate-dependent laws and relate it to a reaction--advection--diffusion description. We also briefly discuss alternative forms of the density-dependent active stress and give a reference parameter set.

\subsection{Dynamic equations}
We use a continuum description based on material and force balance, allowing for exchange of matter and momentum with the surroundings. The state of the isotropic active fluid is given by its density $\rho(\bm x,t)$, velocity $\bm v(\bm x,t)$, and positive regulatory activity $c(\bm x,t)$ in $d$ spatial dimensions. The fluid is transported by flow and diffusion, and continuously removed and replenished, 
\begin{align}
 \partial_t\rho+\bm\nabla\cdot(\rho\bm v)
 &=D_\rho\nabla^2\rho-k_\rho(\rho-\rho_0)+\alpha\rho\Dt\ln c,
 \label{eq:dimrho}
\end{align}
where $\Dt=\partial_t+\bm v\cdot\bm\nabla$ is the material derivative. The current $\rho\bm v-D_\rho\bm\nabla\rho$ includes diffusion with diffusion constant $D_\rho>0$. The linear source term relaxes density toward the reference density $\rho_0$ at rate $k_\rho>0$. The final term represents the response of the renewal rate to the fractional temporal change of the regulatory activity, with dimensionless strength $\alpha$.

The renewal term senses changes of regulatory activity along a trajectory $\bm x(t)$ following the flow, with $\dot{\bm x}=\bm v$. Consequently, a spatially varying activity field can contribute to $\Dt c$ even when it is stationary in the laboratory frame. Along such a trajectory,
\begin{align}
 \int_{t_1}^{t_2}\Dt\ln c\,dt
 &=\ln\frac{c(\bm x(t_2),t_2)}{c(\bm x(t_1),t_1)}.
\end{align}
For $\alpha>0$, an increasing signal increases the net production of material. The fractional rate does not change under a constant rescaling of $c$. In the absence of density relaxation, $k_\rho=0$, diffusion, and compression, the renewal law gives $\rho\propto c^\alpha$.

We now turn to the regulatory activity carried with the fluid. We treat $c$ as an intensive quantity and write
\begin{align}
 \Dt c&=D_c\nabla^2c+c\big[\tau^{-1}(1-c/c_0)+\chi_d(\rho/\rho_0-1)\big].
 \label{eq:dimc}
\end{align}
Thus, local addition or removal of material changes $\rho$ but does not by itself dilute or concentrate $c$. In Eq.~\eqref{eq:dimc}, $D_c>0$ is the signal diffusion constant and $c_0$ a reference signal activity. For $\rho=\rho_0$, the local activity relaxes toward the reference value $c_0$ on the time scale $\tau$.  The spatially uniform state $(\rho,c,\bm v)=(\rho_0,c_0,\bm 0)$ is a steady state of the dynamics. We refer to this reference state as homeostasis.

The last term captures feedback of density onto activity, and we take $\chi_d>0$. This feedback is motivated by observations that density changes can affect signaling through crowding, cell contacts, and mechanical deformation. For example, crowding-induced epithelial extrusion involves Piezo1-dependent mechanosensing and requires sphingosine signaling and Rho-associated kinase activity~\cite{Eisenhoffer.2012}. Mechanical stretch can also activate ERK through the epidermal growth factor receptor (EGFR), with ERK activation in turn promoting contraction~\cite{Hino.2020}. 

Neglecting inertia, local momentum balance gives
\begin{equation}
 (\xi-\eta\nabla^2)\bm v
 =-\bm\nabla\left[\Pi_{\rm eff}^{d}(\rho)-K_\rho\nabla^2\rho\right].
 \label{eq:dimv}
\end{equation}
The effective pressure $\Pi_{\rm eff}^{d}$ combines passive repulsion and isotropic active stress. Its density dependence is discussed below. Friction with the surroundings, characterized by $\xi>0$, opposes flow. The longitudinal viscosity is $\eta\ge0$. For longitudinal flow, it is related to the shear and bulk viscosities $\eta_s$ and $\eta_b$ by $\eta=\eta_b+\tfrac{2(d-1)}{d}\eta_s$. The gradient correction with $K_\rho>0$ regularizes short wavelengths.

\subsection{Effective pressure}
We now specify the density dependence of the effective pressure. We focus on contractile stress, as generated by myosin motors in actin networks~\cite{Prost:2015ev,Hiraiwa:2016ku}. When the contractile contribution increases with density, it can drive flow toward denser regions. If the resulting effective-pressure slope at homeostasis is sufficiently negative, a stationary instability can occur at a finite wave number, as shown in Sec.~\ref{sec:linear}. We consider an effective pressure of the form~\cite{Joanny:2013fm}
\begin{equation}
 \Pi_{\rm eff}^{d}(\rho)=b_m\rho^m-Z_n\rho^n,
 \label{eq:pressurefamily}
\end{equation}
with $m>n>0$ and $b_m,Z_n>0$. Throughout the article, we use the quadratic law $(m,n)=(2,1)$ as our reference and return to the general form at selected points in the analysis.

\subsection{Dimensionless equations}
We measure density in units of $\rho_0$, activity in units of $c_0$, time in units of $\tau$, and length in units of the regulator diffusion length $L_c=\sqrt{D_c\tau}$. The velocity unit is $L_c/\tau$, and the pressure unit is $\xi L_c^2/\tau=\xi D_c$. Retaining the field symbols for the rescaled quantities, we write the signal-dependent contribution to renewal in the more general form $\alpha\rho g(c)\Dt c$, where, without loss of generality, we set $g(1)=1$, since a nonzero value of $g(1)$ can be absorbed into $\alpha$. The dimensionless equations are then
\begin{align}
 \partial_t\rho+\bm\nabla\cdot(\rho\bm v)
 &=D\nabla^2\rho-k(\rho-1)+\alpha\rho g(c)\Dt c,
 \label{eq:rho}\\
 \Dt c&=\nabla^2c+c[1-c+\chi(\rho-1)],
 \label{eq:c}\\
 (1-\ell^2\nabla^2)\bm v
 &=-\bm\nabla[\Pi_{\rm eff}(\rho)-\kappa\nabla^2\rho],
 \label{eq:v}\\
\intertext{with the reference dimensionless effective pressure}
 \Pi_{\rm eff}(\rho)&=\beta\rho^2-\zeta\rho.
 \label{eq:p}
\end{align}
The fractional-rate law introduced above corresponds to
$g(c)=1/c$ and is the main case considered in this article. Absolute-rate sensing corresponds to $g(c)=1$ and will be used for comparison later. With all other terms fixed, all members of this class have the same linearization about homeostasis. Differences between the sensing laws enter through nonlinear terms.

The connection to a reaction--advection--diffusion description follows directly from Eq.~\eqref{eq:c}. Writing
\begin{align}
\Dt c&=\nabla^2c+F(\rho,c)
\end{align} 
with $F(\rho,c)=c[1-c+\chi(\rho-1)]$, the signal-dependent contribution to Eq.~\eqref{eq:rho} becomes exactly
\begin{align}
\alpha\rho g(c)\Dt c&=\alpha\rho g(c)F(\rho,c)+\alpha\rho g(c)\nabla^2c.
\end{align}
Thus, renewal does not distinguish whether a local signal change results from reaction or diffusion, but responds to their net effect. The two contributions cancel wherever $\Dt c=0$, independently of the local signal level. A generic instantaneous description need not impose this relation. If its couplings are matched to the rate law, however, it generates the same trajectories, so patterns alone cannot distinguish the two descriptions.

In these units, homeostasis is $(\rho,c,\bm v)=(1,1,\bm 0)$. For the general law~\eqref{eq:pressurefamily}, the dimensionless pressure is
$\Pi_{\rm eff}(\rho)=\beta_m\rho^m-\zeta_n\rho^n$, with
$\beta_m=b_m\rho_0^m/(\xi D_c)$ and $\zeta_n=Z_n\rho_0^n/(\xi D_c)$. The parameter definitions and a complete reference set of their values are given in Table~\ref{tab:parameters}. This set lies at the meeting point of the stationary and oscillatory instability boundaries derived in Sec.~\ref{sec:linear}. Throughout this work we maintain $\alpha,k,\chi>0$.

\begin{table}[t]
 \caption{Dimensionless parameters and their reference values. The near-onset reference set is at the meeting point of the stationary and oscillatory instability boundaries derived in Sec.~\ref{sec:linear}. The reference values of $\zeta$ and $\chi$ are rounded.}
 \label{tab:parameters}
 \small
 \setlength{\tabcolsep}{3pt}
 \renewcommand{\arraystretch}{1.35}
 \begin{ruledtabular}
 \begin{tabular}{@{}c l c r@{}}
 Symbol & Meaning & Definition & \tablemeaning{Reference\\value} \\
 \hline
 $D$ & Relative diffusivity & $D_\rho/D_c$ & $0.1$ \\[8pt]
 $k$ & \tablemeaning{Homeostatic\\relaxation} & $k_\rho\tau$ & $1$ \\[8pt]
 $\alpha$ & Renewal response & $\alpha$ & $1.2$ \\[8pt]
 $\chi$ & \tablemeaning{Density--regulator\\coupling} & $\chi_d\tau$ & $1.43516$ \\[8pt]
 $\ell^2$ & \tablemeaning{Viscous screening\\length squared} & $\dfrac{\eta}{\xi D_c\tau}$ & $0.2$ \\[8pt]
 $\beta$ & Repulsion strength & $\dfrac{b\rho_0^2}{\xi D_c}$ & $2$ \\[8pt]
 $\zeta$ & Contractile activity & $\dfrac{Z\rho_0}{\xi D_c}$ & $6.31990$ \\[8pt]
 $\kappa$ & Gradient stiffness & $\dfrac{K_\rho\rho_0}{\xi D_c^2\tau}$ & $1$ \\[8pt]
 \end{tabular}
 \end{ruledtabular}
\end{table}

\section{Spatially homogeneous dynamics}
\label{sec:spatiallyHomDyn}
In this section, we isolate the feedback between renewal and regulatory activity from transport and mechanics by considering spatially uniform solutions. We first study the linear stability of homeostasis and show how this coupling can destabilize it through an oscillatory instability. We then consider the nonlinear dynamics and treat the integrable case $\alpha=1$ separately. Finally, we determine how the boundary of the homeostatic basin of attraction changes away from the Hopf bifurcation.

\subsection{Homeostasis and oscillatory instability}
\label{sec:spatiallyHomDynLinStab}
For spatially uniform fields, pressure gradients vanish and force balance gives zero flow, so the effective pressure drops out of the dynamics. Diffusion and advection also vanish. For the fractional-rate law, $g(c)=1/c$, Eqs.~\eqref{eq:rho} and \eqref{eq:c} reduce to
\begin{align}
\dot R&=-k(R-1)+\alpha R\phi(R,C),\label{eq:homR}\\
\dot C&=C\phi(R,C),\label{eq:homC}
\end{align}
with
\begin{equation}
\phi(R,C)=1-C+\chi(R-1).
\end{equation}
Here, $R(t)$ and $C(t)$ denote the uniform fluid density and regulatory activity. The same fractional rate $\phi=\dot C/C$ that governs the activity also contributes to renewal. For $C>0$, stationarity of the regulatory activity requires $\phi=0$. The density equation then reduces to density relaxation, so the only positive stationary state is $(R,C)=(1,1)$. We do not consider boundary fixed points at $C=0$.

\begin{figure}[t]
 \includegraphics[width=\linewidth]{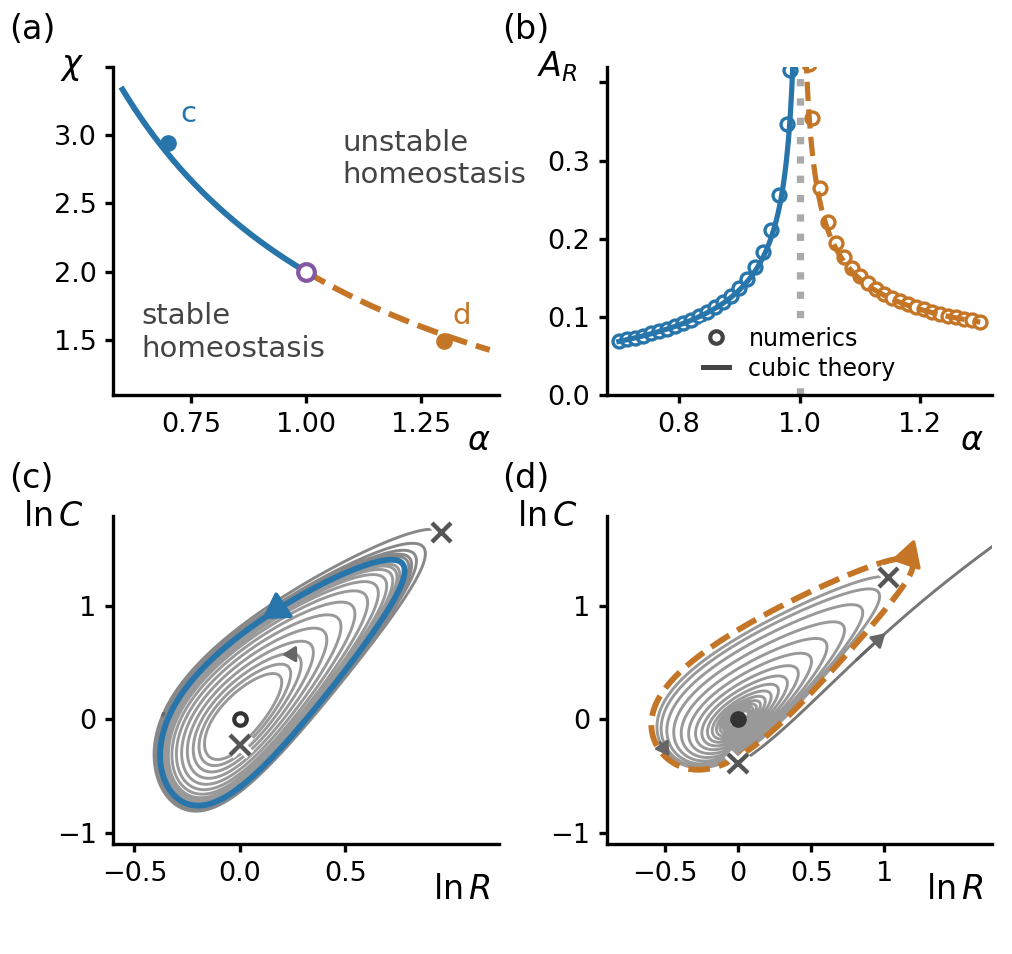}
\caption{Homogeneous dynamics for $k=1$.
(a) Hopf boundary $\alpha\chi=2$ with supercritical (solid blue line) and subcritical onset (orange dashed). Dots locate parameter values for panels (c,d). Open circle: integrable point $\alpha=1$.
(b) Density amplitude $A_R=(R_{\max}-R_{\min})/2$ as a function of the renewal response $\alpha$. Open circles: numerical cycles, lines: cubic result $a_*=\sqrt{-\mu/\gamma}$. Blue: stable cycles at $\Gamma=2.001$, orange: unstable cycles at $\Gamma=1.999$. 
(c,d) Stable and unstable cycles in $(\ln R,\ln C)$ at $(\alpha,\Gamma)=(0.7,2.06)$ and $(1.3,1.94)$, respectively. Gray curves: forward trajectories, crosses: starting points of trajectories, arrowheads: forward direction. Open and filled central dots denote unstable and stable homeostasis.}
\label{fig:homogeneous}
\end{figure}

With $\Gamma=\alpha\chi$, the growth exponents $\lambda$ of a small perturbation of the homeostatic state are determined by
\begin{align}
\lambda^2+(k+1-\Gamma)\lambda+k&=0.\label{eq:homchar}
\end{align}
For $k>0$, the homeostatic state loses linear stability through an oscillatory instability at 
\begin{align}
 \Gamma_H&=k+1,\label{eq:homhopf}
\end{align}
with critical angular frequency $\omega_0=\sqrt{k}$, Fig.~\ref{fig:homogeneous}(a). Near onset, perturbations spiral toward homeostasis below the threshold and away above it. The onset frequency is finite and combines both relaxation rates, which is directly seen from its expression in dimensional units, $\sqrt{k_\rho/\tau}$. 

It is useful to contrast this result with renewal controlled only by the instantaneous signal level. For a contribution $R f(C)$, with $f(1)=0$, the growth exponents about homeostasis satisfy
\begin{equation}
\lambda^2+(k+1)\lambda+k-\chi f'(1)=0.
\end{equation}
The coefficient of $\lambda$ remains $k+1>0$, independently of the strength of the level-dependent feedback. Thus, with the other couplings fixed, control by the signal level alone cannot produce the homogeneous Hopf instability found above.

The physical mechanism underlying oscillations can be understood by following the regulator's moving target value, $C_{\rm target}(R)=1+\chi(R-1)$.  A small increase in density from homeostasis, with $C$ initially unchanged, raises the target above $C$ and causes the regulator to increase. The resulting positive relative signal change reinforces the initial density increase. As $C$ catches up with the target, the extra renewal weakens, allowing homeostatic relaxation to turn the density downward while the regulator is still increasing. Density reduction lowers the regulatory target. The signal eventually exceeds that falling target and begins to decrease, suppressing renewal and reinforcing the density decrease. At low density, homeostatic replenishment promotes recovery, the target rises again, and the decreasing regulator eventually turns upward. 

\subsection{Criticality and the limits of homogeneous saturation}
\label{sec:criticalityAndSaturation}
We now turn to the nonlinear dynamics close to homeostasis. We introduce coordinates centered on homeostasis and normalized such that the linear dynamics at onset is a rotation,
\begin{align}
 \bar R&=R-1,\\
 \bar C&=\frac{\alpha(C-1)-\bar R}{\omega_0}.
\end{align}
At the Hopf bifurcation, $\Gamma=k+1$, Eqs.~\eqref{eq:homR} and \eqref{eq:homC} become
\begin{align}
 \dot{\bar R}&=-\omega_0\bar C+k\bar R^2-\omega_0\bar R\bar C,\\
 \dot{\bar C}&=\omega_0\bar R+\tfrac{\omega_0}{\alpha}(1-\alpha)\bar R^2
 +[1+\tfrac{k-1}{\alpha}]\bar R\bar C
 -\tfrac{\omega_0}{\alpha}\bar C^2.
\end{align}

A near-identity transformation puts these equations into Hopf normal form and gives the radial equation
\begin{equation}
 \dot a=\mu a+\gamma a^3+O(a^5,\mu a^3),
 \label{eq:homradial}
\end{equation}
where $a^2=\bar R^2+\bar C^2$ to leading order. The time unit is unchanged, and the coefficients are
\begin{align}
 \mu&=\frac{\Gamma-(k+1)}{2},\\
 \gamma&=\frac{(k+1)(\alpha-1)}{8\alpha}.
 \label{eq:homl1}
\end{align}
The sign of the cubic term determines the local bifurcation type. For $0<\alpha<1$, we have $\gamma<0$ and the Hopf bifurcation is supercritical. An attracting periodic orbit appears for $\mu>0$ with leading amplitude
\begin{equation}
 a_*^2=\frac{4\alpha}{1-\alpha}\frac{\alpha\chi-(k+1)}{k+1},
 \label{eq:homamp}
\end{equation}
Fig.~\ref{fig:homogeneous}(b). Amplitude perturbations decay at rate $2\mu$ to leading order, while a phase shift remains neutral, Fig.~\ref{fig:homogeneous}(c).

For $\alpha>1$, $\gamma>0$ and the Hopf bifurcation is subcritical. Equation~\eqref{eq:homamp} then describes a periodic orbit on the linearly stable side, $\mu<0$, whose amplitude perturbations grow at rate $-2\mu>0$. This unstable orbit locally separates trajectories returning to homeostasis from trajectories that escape to large density and regulatory activity, Fig.~\ref{fig:homogeneous}(d). Thus, subcriticality here does not imply coexistence of a stable fixed point and a stable finite-amplitude homogeneous cycle. The local reduction does not determine the shape and extent of this basin boundary far from onset; we return to its global continuation in Sec.~\ref{sec:globalhom}.

At $\alpha=1$, the cubic coefficient $\gamma$ vanishes. Hence the three regimes are distinguished by attracting cycles for $\alpha<1$, neutral cycles at $\alpha=1$, and the unstable branch for $\alpha>1$. The middle case is not a generic generalized Hopf (Bautin) point, which would require, in particular, a nonzero quintic radial coefficient~\cite{Kuznetsov.2004}. Instead, the kinetics is more degenerate: an entire family of periodic orbits replaces amplitude selection, as we now show.

\subsection{The integrable case \texorpdfstring{$\alpha=1$}{alpha=1}}\label{sec:alphaeqonehom}
For $\alpha=1$, renewal alone leads to $R\propto C$. This motivates considering the ratio $R/C$ when homeostatic relaxation is also present. Together with the reciprocal activity, it gives the variables
\begin{align}
 U&=C^{-1},\\
 V&=R/C.
 \label{eq:homreciprocalvars}
\end{align}
From Eqs.~\eqref{eq:homR} and \eqref{eq:homC}, their dynamics for $\alpha=1$ and arbitrary $\chi$ is
\begin{align}
\dot U&=1+(\chi-1)U-\chi V,
\label{eq:dUdt}\\
\dot V&=k(U-V)
\label{eq:dVdt}
\end{align}
and thus affine linear. The inverse transformation is
\begin{align}
 C&=U^{-1},\\
 R&=V/U.
\end{align}
Finite positive activity and density correspond to $U>0$ and $V>0$, and homeostasis is at $(U,V)=(1,1)$.  A bounded transformed trajectory need not represent bounded original fields, because the activity diverges if $U=0$ is reached.

Eliminating $V$ from Eqs.~\eqref{eq:dUdt} and \eqref{eq:dVdt} gives
\begin{equation}
 \ddot U+(k+1-\chi)\dot U+k(U-1)=0.
\end{equation}
At the critical point $\chi=k+1$, the damping term vanishes and $U$ oscillates harmonically about $1$. At this point, the quantity
\begin{equation}
 \mathcal H(U,V)=\frac12\left[k(U-V)^2+(V-1)^2\right]
 \label{eq:H}
\end{equation}
is conserved, $d\mathcal H/dt=0$, and vanishes at homeostasis. For every $h>0$, the level set $\mathcal H=h$ is an ellipse surrounding homeostasis in the $(U,V)$ plane. Conservation confines each trajectory to one such curve, giving periodic motion with period
\begin{equation}
 T=\frac{2\pi}{\sqrt{k}}
\end{equation}
and an amplitude that is determined by the initial condition. The independence of the period from the amplitude is a consequence of the exact linearization for the regulator kinetics used here. Homeostasis is therefore a nonlinear center, surrounded by a family of neutrally stable periodic orbits. 

The conservation law also determines which transformed orbits represent finite physical trajectories. On $\mathcal H=h$, the maximum excursion of $U$ from $1$ is $\sqrt{2(k+1)h/k}$. A nontrivial periodic orbit remains in $U,V>0$ precisely when
\begin{equation}
 0<h<\frac{k}{2(k+1)}.
 \label{eq:physicalorbits}
\end{equation}
This condition also keeps $V$ positive, since its maximum excursion from $1$ is $\sqrt{2h}$. At the upper endpoint, the orbit touches $U=0$ at positive $V$, giving an unbounded excursion of both original fields.

To characterize the closed orbits in $(R,C)$ space, multiply $\mathcal H=h$ by $2C^2$, which gives
\begin{equation}
 (k+1)R^2-2RC+(1-2h)C^2-2kR+k=0.
 \label{eq:homellipse}
\end{equation}
For the physical range in Eq.~\eqref{eq:physicalorbits}, these curves are ellipses surrounding homeostasis. The density ranges from $1/(1+\delta_h)$ to $1/(1-\delta_h)$, where $\delta_h>0$ is given by
\begin{equation}
 \delta_h^2=\frac{2h}{k(1-2h)}.
\end{equation}
As $h$ approaches the upper limit in Eq.~\eqref{eq:physicalorbits}, $\delta_h$ approaches $1$ and the maximum density diverges. In the $(U,V)$ plane, the limiting orbit is still a finite ellipse and touches $U=0$. This representation of diverging trajectories is useful in the analysis of the homeostatic basin boundary as $\alpha\to1^+$ in the next subsection and App.~\ref{app:compact}.

\subsection{Global basin geometry}\label{sec:globalhom}
\begin{figure}[t]
\includegraphics[width=\linewidth]{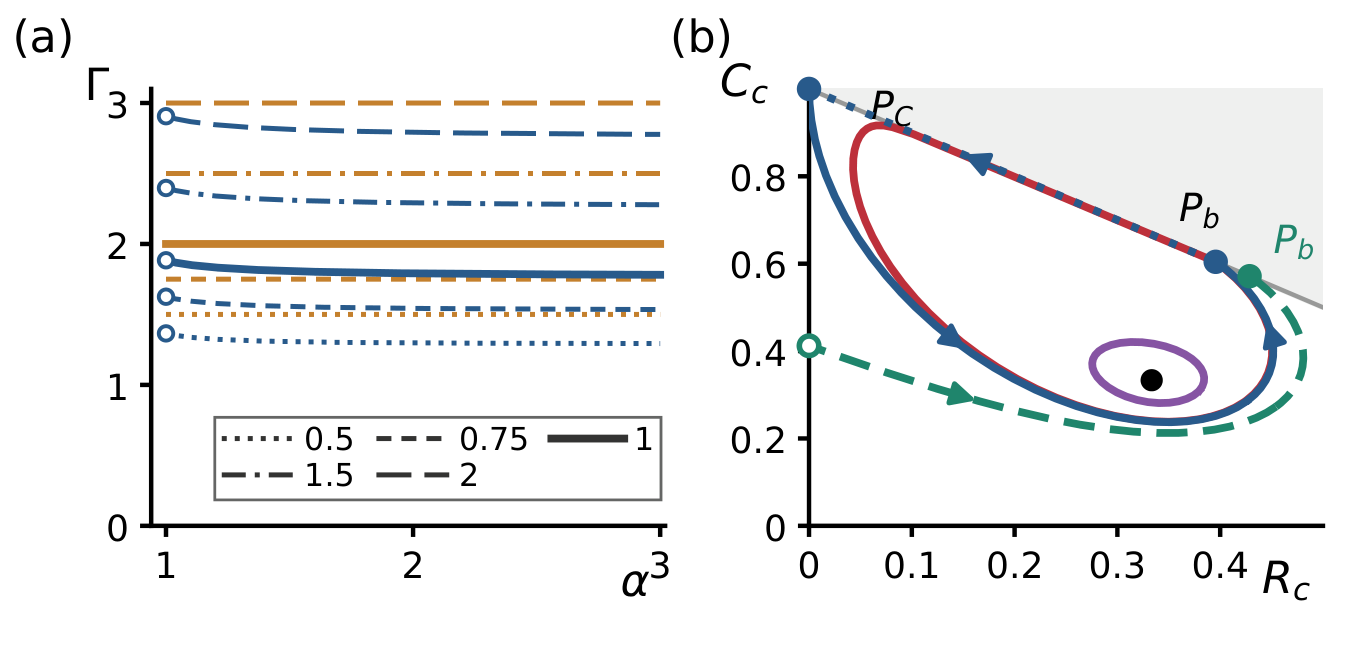}
\caption{Global transition and homogeneous basin geometry. (a) Global transition curves $\Gamma_g(\alpha,k)$ (blue) and Hopf thresholds $\Gamma_H=k+1$ (orange). Each line style denotes one value of $k$, as indicated in the legend. Open circles mark the limits as $\alpha\to1^+$. (b) Compactified phase plane in the $(R_c,C_c)$ coordinates at $\alpha=1.2$ and $k=1$. Black dot: homeostasis;
purple line: unstable cycles for $\Gamma=1.9900$; red line: unstable cycle for $\Gamma=1.8431$; blue line: interior (solid) and return connection along the infinity edge (dotted) for $\Gamma_g\simeq1.8331$; green dashed curve: open separatrix for $\Gamma=1.6$ with an open circle at its finite $R=0$ endpoint; dots: $P_b$ and $P_C$. Arrows indicate flow direction, and gray indicates the region outside the physical domain.}
 \label{fig:globalhom}
\end{figure}

The unstable periodic orbit found in Sec.~\ref{sec:criticalityAndSaturation} delimits the homeostatic basin near the subcritical Hopf bifurcation. To follow this orbit farther from onset, we fix $\alpha>1$ and decrease $\Gamma=\alpha\chi$ below the Hopf threshold $\Gamma_H=k+1$. Numerical continuation identifies a global transition curve $\Gamma_g(\alpha,k)$ below this threshold, Fig.~\ref{fig:globalhom}(a). The primary unstable cycle exists for $\Gamma_g<\Gamma<\Gamma_H$. Its amplitude and period in physical time diverge as $\Gamma$ decreases toward $\Gamma_g$. Homeostasis remains linearly stable across this global transition.

To resolve the limiting geometry, Appendix~\ref{app:compact} maps the positive $(R,C)$ quadrant into a bounded triangle with coordinates $(R_c,C_c)$. The edge $R_c+C_c=1$ represents infinity, with position along it recording the relative contributions of the two fields. Three fixed points of the compactified equations organize the boundary flow. The point $P_C=(0,1)$ represents activity-dominated infinity, the attracting point $P_R=(1,0)$ represents density-dominated infinity, and $P_b=\left(\frac{\alpha}{\alpha+\Gamma}, \frac{\Gamma}{\alpha+\Gamma}\right)$ represents balanced divergence with $C/R\to\Gamma/\alpha$.

At $\Gamma_g$, the unstable periodic orbit approaches a heteroclinic cycle in the compactified phase plane, Fig.~\ref{fig:globalhom}(b). The interior trajectory from $P_C$ to $P_b$ closes the loop with the return connection already present along the infinity edge. The return connection from $P_b$ to $P_C$ lies entirely at infinity in the original variables. The transition is related to the global connection bifurcations discussed in Ref.~\cite{Kuznetsov.2004}, with one connection at infinity and a nonhyperbolic fixed point at $P_b$.

Numerical continuation below the transition also finds an open separatrix separating return to homeostasis from escape. Followed backward, it meets the physical boundary $R=0$ at finite activity. Followed forward, it approaches $P_b$. Along this distinguished trajectory, $C/R\longrightarrow\chi$ and 
\begin{align}
R,C&\propto\exp\left[\frac{k}{\alpha-1}t\right].
\label{eq:balancedgrowth}
\end{align}
The fields therefore diverge only as physical time tends to infinity. Generic escape toward $P_R$ gives finite-time divergence with $C/R\to0$. The homeostatic basin can thus persist after its boundary ceases to be a closed periodic orbit.

The limit $\alpha\to1^+$ is singular because the entire infinity edge becomes stationary at $\alpha=1$. The exact linear reduction of Sec.~\ref{sec:alphaeqonehom} nevertheless identifies the limiting connection. The trajectory issuing from $P_C$ must become tangent to $U=1/C=0$ at $P_b$, as derived in App.~\ref{app:globalaeqone}. For $k=1$, this gives $\Gamma_g(\alpha,1)\to1.88434$ as $\alpha\to1^+$, consistent with numerical continuation. The limiting transition therefore occurs below the Hopf threshold $\Gamma_H=2$, where the integrable system has its family of finite periodic orbits. A related divergence of cycle amplitude and period occurs in an autocatalytic reaction model~\cite{Brons.2001}.

The value $\alpha=1.2$ used in the spatial analysis below lies on the subcritical side of the homogeneous Hopf bifurcation. For $k=1$, the global transition occurs at $\Gamma_g\simeq1.8331$, whereas the reference meeting point of the spatial instabilities has $\Gamma_*\simeq1.7222$. The latter therefore lies below the global transition: homeostasis remains locally attracting, but its basin boundary is already the open separatrix rather than an unstable periodic orbit. The instabilities considered below consequently arise from spatially varying modes rather than from the homogeneous Hopf mode.

\section{Linear instabilities of homeostasis}
\label{sec:linear}
We return to the full system, for which mechanics matters. In this section, we study the linear stability of homeostasis and determine how it depends on contractility and regulatory feedback. The nonlinear dynamics will be investigated in subsequent sections.

\subsection{Linearization of the dynamic equations}

We consider small perturbations $u=\rho-1$ and $w=c-1$ about homeostasis. For a Fourier component with wave vector $\bm q$, we write the perturbations as $u_{\bm q}(t)e^{\ii\bm q\cdot\bm x}$ and $w_{\bm q}(t)e^{\ii\bm q\cdot\bm x}$. The linearized force balance gives the velocity amplitude
\begin{equation}
 \bm v_{\bm q}
 =-\frac{\ii\bm q[\Pi_{\rm eff}'(1)+\kappa q^2]}
         {1+\ell^2q^2}\,u_{\bm q},
\end{equation}
where $q=|\bm q|$. The pressure slope at homeostasis $\Pi_{\rm eff}'(1)$ reduces to $2\beta-\zeta$ for Eq.~\eqref{eq:p}. A negative slope favors flow toward regions of increased density, while the gradient term opposes short-wavelength density variations.

Eliminating the velocity from the linearized equations gives
\begin{equation}
 \frac{d}{dt}
 \begin{pmatrix}u_{\bm q}\\ w_{\bm q}\end{pmatrix}
 =
 \begin{pmatrix}
  \Gamma-A(q)&-\alpha B(q)\\
  \chi&-B(q)
 \end{pmatrix}
 \begin{pmatrix}u_{\bm q}\\ w_{\bm q}\end{pmatrix},
\end{equation}
where $\Gamma=\alpha\chi$ and
\begin{align}
 A(q)&=k+Dq^2+
 \frac{q^2[\Pi_{\rm eff}'(1)+\kappa q^2]}{1+\ell^2q^2},
 \label{eq:A}\\
 B(q)&=1+q^2.
 \label{eq:B}
\end{align}
The coefficient $A$ combines homeostatic relaxation, density diffusion, and the mechanical response, while $B$ describes relaxation and diffusion of regulatory activity. Because $g(1)=1$, this linearization is the same for all renewal laws introduced in Sec.~\ref{sec:system}. 

For Fourier amplitudes proportional to $e^{\lambda t}$, the eigenvalues $\lambda(q)$ satisfy
\begin{equation}
 \lambda^2+[A(q)+B(q)-\Gamma]\lambda+A(q)B(q)=0.
 \label{eq:disp}
\end{equation}
The pressure law enters the linearized equations only through the slope $\Pi_{\rm eff}'(1)$. Thus, with all other parameters fixed, pressure laws with the same slope at homeostasis have the same dispersion relation and critical modes. For the power-law family at fixed $\beta_m$, a threshold at the critical slope $\Pi_{\rm eff,c}'(1)$ is reached at contractility $\zeta_{n,c}=(m\beta_m-\Pi_{\rm eff,c}'(1))/n$.

Since $B(q)>0$, homeostasis is linearly stable if $A(q)>0$ and $A(q)+B(q)>\Gamma$ for every allowed wave number. At $q=0$, these conditions recover the homogeneous stability result of Sec.~\ref{sec:spatiallyHomDynLinStab}. For a given mode, oscillatory marginality occurs at $A(q)+B(q)=\Gamma$ with $A(q)>0$, and stationary marginality occurs at $A(q)=0$ with $B(q)>\Gamma$. These conditions can bound the region of stable homeostasis only where no other mode is already unstable. We now discuss the two instabilities in turn.

\subsection{Stationary instability}
A zero eigenvalue occurs when $A(q_S)=0$. The other eigenvalue is $\Gamma-B(q_S)$, so this corresponds to a simple stationary onset if $\Gamma<B(q_S)$ and all other wave numbers are stable. Defining $\kappa_s=\kappa+\ell^2D$, we can write
\begin{equation}
 A(q)=
 \frac{k+[D+\ell^2k+\Pi_{\rm eff}'(1)]q^2+\kappa_s q^4}
      {1+\ell^2q^2}.
\end{equation}
For continuous wave numbers, the numerator first reaches zero at a double root in $q^2$. This determines the critical wave number and, for the quadratic pressure law, the critical contractility,
\begin{align}
 q_S^2&=\sqrt{k/\kappa_s},
 \label{eq:qS}\\
 \zeta_S&=2\beta+D+\ell^2k+2\sqrt{k\kappa_s}.
 \label{eq:pS}
\end{align}

\begin{figure}[t]
\includegraphics[width=\linewidth]{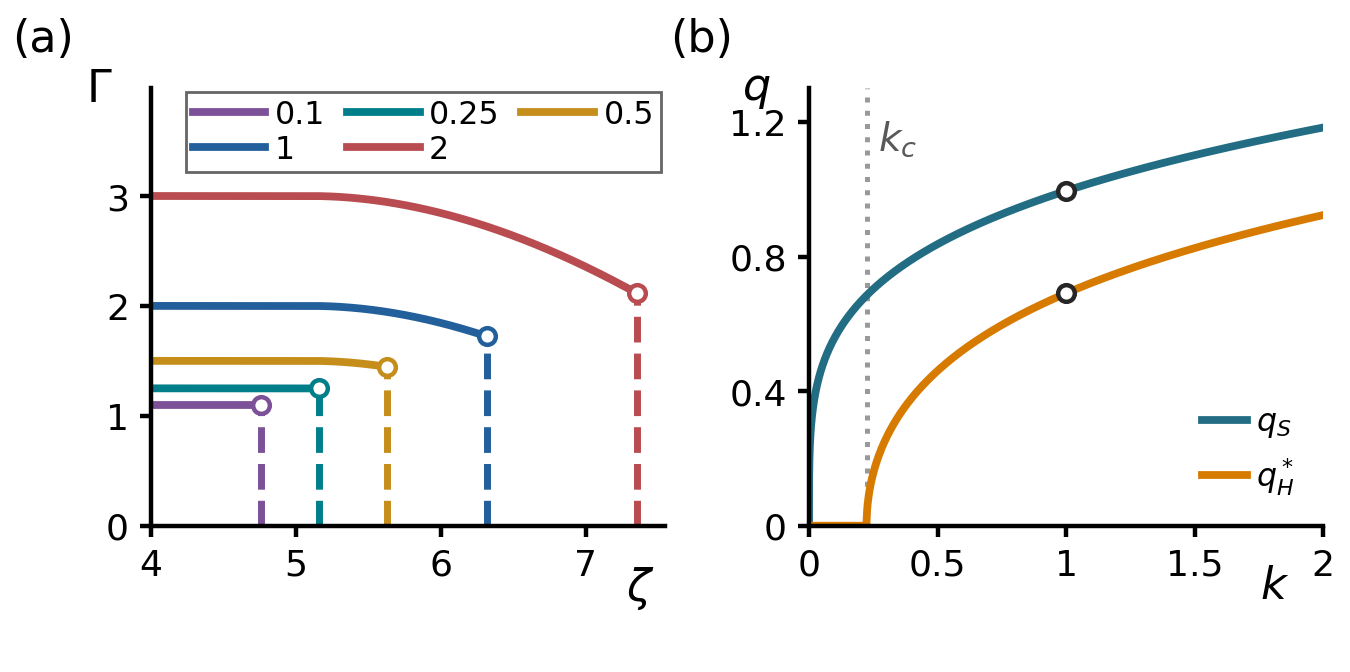}
\caption{Effect of contractility and homeostatic relaxation on linear stability. (a) Oscillatory (solid) and stationary (dashed) onset boundaries in the $(\zeta,\Gamma)$ plane. Colors identify the values of $k$ shown in the legend. Open circles: meeting points. For each $k$, homeostasis is stable below the solid curve and to the left of the dashed line. (b) Stationary wave number $q_S$ and oscillatory wave number $q_H^*$ at the meeting point for each $k$. The oscillatory mode is homogeneous for $k\le k_c\simeq0.224$. Open circles indicate $k=1$. Other parameters are $D=0.1$, $\ell^2=0.2$, $\kappa=1$, and $\beta=2$.}
\label{fig:linear}
\end{figure}

Relaxation toward the homeostatic density suppresses stationary instabilities at sufficiently long wavelengths, since $A(q)\to k>0$ as $q\to0$. Diffusion and gradient regularization stabilize short wavelengths, with $A(q)\sim(\kappa_s/\ell^2)q^2$ for $\ell>0$ and $A(q)\sim\kappa_s q^4$ for $\ell=0$ as $q\to\infty$. Contractility can overcome these restoring effects in an intermediate band of wave numbers. Increasing $k$ raises the stationary threshold and the selected wave number, Fig.~\ref{fig:linear}. The independence of the stationary threshold from $\Gamma$ has a simple origin. At a stationary onset, $\lambda=0$, and the linearized signal equation gives $\chi u_{\bm q}-w_{\bm q}=q^2w_{\bm q}$. Thus, the local reaction term and signal diffusion exactly balance, so that their sum does not contribute to renewal.

To expose the role of this cancellation, we leave the signal dynamics unchanged but weight the diffusive contribution to renewal by a factor $\theta$, with $\theta=1$ recovering the rate law and $\theta=0$ suppressing the response to signal diffusion. The trace of the linearized dynamics is unchanged, while its determinant becomes
\begin{align}
\det L_\theta(q)&=A(q)B(q)-\Gamma(1-\theta)q^2.
\label{eq:dettheta}
\end{align}
Reducing $\theta$ therefore leaves the candidate Hopf condition unchanged but shifts the stationary threshold and can make the stationary instability occur first. For the reference parameters of Table~\ref{tab:parameters}, the two instabilities meet at $\zeta\simeq6.31990$, whereas for $\theta=0$ the stationary instability occurs already at $q\simeq0.915$ and $\zeta\simeq5.2540$.

\subsection{Oscillatory instability}
An oscillatory mode with wave number $q_H$ becomes marginal when
\begin{equation}
A(q_H)+B(q_H) =  \Gamma,
 \label{eq:hopf}
\end{equation}
with $A(q_H)>0$. Its frequency at onset satisfies
\begin{equation}
 \omega_H^2=A(q_H)B(q_H).
\end{equation}
The first oscillatory mode minimizes $A+B$, so that mechanical relaxation and regulatory diffusion jointly select its wavelength.

Explicitly, let us define $\kappa_o=\kappa+\ell^2(D+1)$. For $\Pi_{\rm eff}'(1)\ge-(D+1)$, the minimum of $A+B$ is at $q_H=0$, recovering the homogeneous Hopf threshold~\eqref{eq:homhopf}. For $\Pi_{\rm eff}'(1)<-(D+1)$, the minimum moves to finite wave number. The corresponding onset boundary can be parameterized by $q_H$:
\begin{align}
 \Pi_{\rm eff}'(1)&=-(D+1)-2\kappa_o q_H^2-\ell^2\kappa_o q_H^4,
 \label{eq:pH}\\
 \Gamma_H&=k+1-\kappa_oq_H^4.
 \label{eq:GammaH}
\end{align}
These expressions follow by minimizing $A(q)+B(q)$ with respect to $q^2$ and using the Hopf condition $\Gamma_H=A(q_H)+B(q_H)$. Contractility therefore lowers the feedback strength required for oscillatory onset and can select a spatially modulated oscillation, Fig.~\ref{fig:linear}(a). Only portions for which $A(q_H)>0$ and no other wave number is already unstable bound the region of stable homeostasis. 

\subsection{Meeting of stationary and oscillatory boundaries}
\label{sec:meetingPoint}
The stationary and oscillatory onset boundaries meet at $\zeta=\zeta_S$, where $\Gamma_*=\min_q[A(q;\zeta_S)+B(q)]$. The critical oscillatory mode is homogeneous, $q_H^*=0$, if the pressure slope $\Pi_{\rm eff}'(1)$ at stationary onset satisfies $\Pi_{\rm eff}'(1)\ge -(D+1)$. For a more negative slope, $q_H^*$ is nonzero. For the quadratic pressure law, $\Pi_{\rm eff}'(1)=2\beta-\zeta_S$ at stationary onset, and the nonzero wave number satisfies
\begin{equation}
 \ell^2\kappa_o(q_H^*)^4+2\kappa_o(q_H^*)^2
 +D+1+2\beta-\zeta_S=0.
\end{equation}
The feedback strength at the meeting point is
\begin{equation}
 \Gamma_*=k+1-\kappa_o(q_H^*)^4.
\end{equation}
At the stationary threshold, the density relaxation factor takes the form
\begin{equation}
 A(q;\zeta_S)=
 \frac{\kappa_s(q^2-q_S^2)^2}{1+\ell^2q^2}.
\end{equation}

At the meeting point, $A(q)$ has its minimum at $q_S$. For $q>q_S$, both $A(q)$ and $B(q)$ exceed their values at $q_S$. At $q_S$, the derivative of $A+B$ with respect to $q^2$ is $1$, so decreasing $q$ slightly lowers $A+B$. Its minimum therefore lies at $q_H^*<q_S$. Figure~\ref{fig:linear}(b) shows their dependence on $k$, including the emergence of a finite $q_H^*$ as homeostatic relaxation increases.

The reference set in Table~\ref{tab:parameters} lies at a meeting point with both critical wave numbers nonzero. This is the stationary--Hopf mode interaction considered in the following nonlinear analysis.

\section{Nonlinear state selection and coexistence}
\label{sec:numerical}
We now examine the nonlinear states of the full one-dimensional equations. First, we present stationary patterns and standing waves near the meeting point of the two onset boundaries. We then explore a broader parameter range, describe additional states, and summarize the results in a state diagram. All simulations in this section use a periodic interval of length $L=20\pi$ and, unless indicated otherwise, the parameter values in Table~\ref{tab:parameters}. The numerical methods are described in App.~\ref{app:numerics}.

\subsection{Stationary patterns and standing waves}
\label{sec:statPatternsAndStandWaves}
\begin{figure}[t]
 \includegraphics[width=\linewidth]{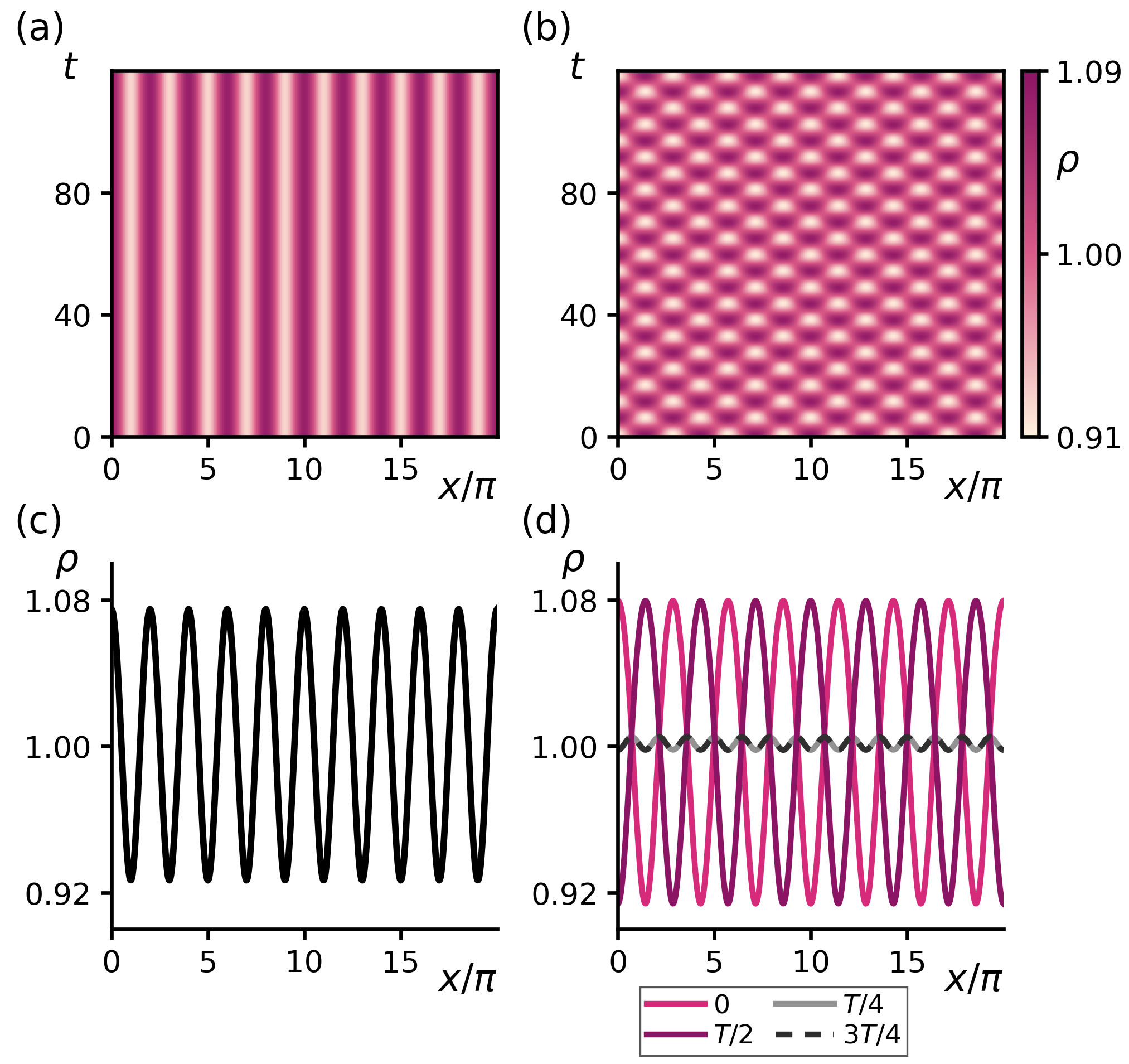}
 \caption{Coexisting stationary pattern and standing wave.
 (a,b) Kymographs for the density $\rho$.
 (c) Stationary density profile with dominant wave number $q=1$.
 (d) Density profiles of the standing wave with dominant wave number
$q=0.7$ and period $T\simeq10.7$, shown at four phases separated by $T/4$.
 Parameters are $\alpha=1.2$, $\chi=1.435722$,
 $\zeta=6.324901$, $k=1$, $D=0.1$, $\ell^2=0.2$,
 $\kappa=1$ and $\beta=2$, giving $\Gamma=\alpha\chi\simeq1.722867$.}
 \label{fig:spatialstates}
\end{figure}

Figure~\ref{fig:spatialstates} shows a stationary pattern and a standing
wave obtained by solving the full dynamical equations
\eqref{eq:rho}--\eqref{eq:p} at the same parameter values from separately
prepared initial conditions. The parameters lie near the meeting point
of the two onset boundaries at $\alpha=1.2$. At this meeting point, the
critical wave numbers on the periodic interval are $q=1$ for the
stationary instability and $q=0.7$ for the oscillatory instability.

The stationary state has a profile with ten density maxima over the domain, corresponding to $q=1$ and wavelength $2\pi$, Fig.~\ref{fig:spatialstates}(a,c). The standing wave instead has dominant wave number $q=0.7$, wavelength $20\pi/7$ and full-state period $T\simeq10.7$, Fig.~\ref{fig:spatialstates}(b,d). Its two counterpropagating principal components have equal powers within numerical precision, and the pattern shows no detectable drift in our solutions.

We tested each state separately with a weak perturbation at the wave number of the competing pattern and with a weak broadband perturbation of both density and regulatory activity. In each test, the fields returned to the corresponding unperturbed state up to a spatial translation and, for the standing wave, a temporal phase shift. Repeating the unperturbed simulations with $N=1024$ instead of $N=512$ gave closely agreeing profiles and standing-wave periods. These results provide numerical evidence for coexistence of a stable stationary pattern and a stable standing wave on the finite domain $L=20\pi$.

On the periodic interval $L=20\pi$, the standing wave in
Fig.~\ref{fig:spatialstates} is linearly stable apart from the neutral modes associated with spatial translation and temporal phase. Continuing this wave to
$(\chi,\zeta)=(1.45,6.32)$ along the straight parameter segment, we find
that a perturbation dominated by the $q=0.6$ and $q=0.8$ sidebands grows
with a Floquet exponent of about $5.0\times10^{-4}$. Direct integration
from the perturbed wave confirms the development of a spatial modulation.
At the parameters of Fig.~\ref{fig:spatialstates}, the same sideband
sector decays, but repeating the wave on $L=160\pi$ admits longer-wavelength
modulations. A perturbation dominated by $q=0.6875$ and $q=0.7125$ then grows
at a rate of $6.9\times10^{-5}$. Thus, the stability of the standing wave in
Fig.~\ref{fig:spatialstates} depends on the accessible modulation
wavelengths.

The weakly nonlinear analysis in Sec.~\ref{sec:amplitudes} examines how mutual suppression of stationary and oscillatory order can support this bistability.

\subsection{Other nonlinear states}
\label{sec:otherStates}

Numerical integration over a broader parameter range reveals several forms of time-dependent behavior. Figure~\ref{fig:additionalstates} shows four examples. To classify them for the state diagram presented below, we use the spatial structure of the patterns together with recurrence tests for the density and regulatory activity fields; see App.~\ref{app:numerics} for details.

In the spatially modulated standing wave of Fig.~\ref{fig:additionalstates}(a), the density oscillates at fixed spatial locations, with neighboring oscillations reaching their maxima at different times. The oscillation amplitude varies across the domain and appears constant in time over the window shown. Both fields recur after one period without a spatial shift.
\begin{figure}[t]
\includegraphics[width=\linewidth]{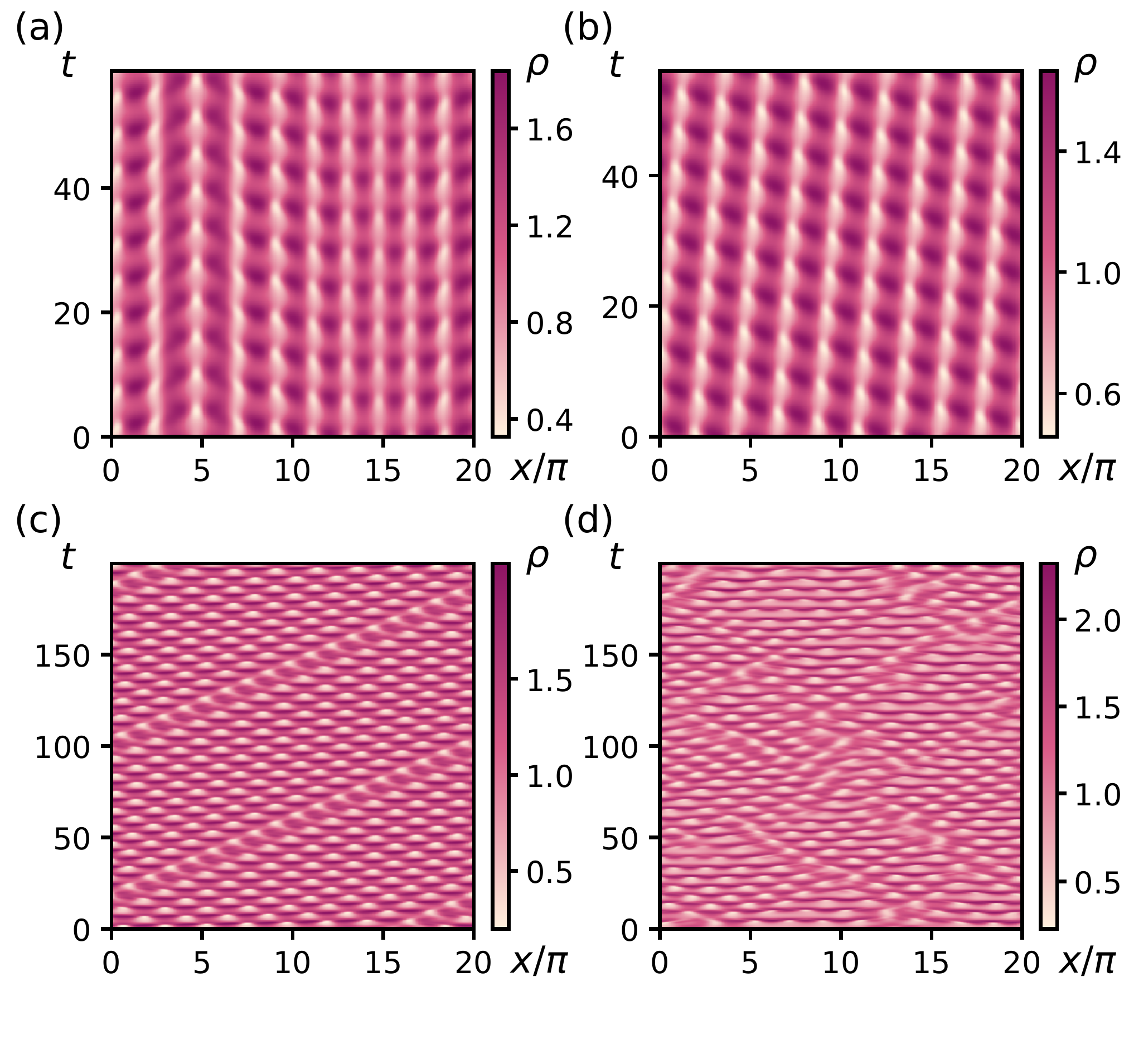}
\caption{Density kymographs of representative states.
(a) Spatially modulated standing wave at $(\alpha,\chi,\zeta)=(1.2,1.2,6.6)$.
(b) Traveling wave at $(0.7,2.2,6.55)$.
(c,d) Carrier waves with regular (c) and irregular (d) envelopes at $(0.7,2.3,6.7)$ and $(0.7,2.6,6.6)$, respectively.
Other parameter values are $k=1$, $D=0.1$, $\ell^2=0.2$, $\kappa=1$, and $\beta=2$.}
\label{fig:additionalstates}
\end{figure}

In the traveling wave shown in Fig.~\ref{fig:additionalstates}(b), the heights of the density maxima oscillate as the maxima move across the domain. The trajectory is periodic up to a spatial translation. After a time $T$, both the density and regulatory activity profiles recur, shifted by the same distance $\Delta x$.

In Figure~\ref{fig:additionalstates}(c,d), we observe density oscillations that are nearly standing on the scale of the peak spacing, while their amplitude envelope drifts across the domain. We refer to the nearly standing waves as carrier waves. The envelope drifts coherently in (c) and changes shape irregularly in (d). Neither trajectory met the convergence criteria by the end of the displayed window, and the long-time dynamics remain unresolved.

For other parameter values, we also obtained spatially homogeneous oscillations, in which density and regulatory activity vary periodically in time while remaining uniform in space. The next subsection summarizes where these oscillations and the spatially patterned states occur.

\subsection{Numerical state diagrams and further coexistence}
\label{sec:statediagram}

\begin{figure}[t]
\includegraphics[width=\linewidth]{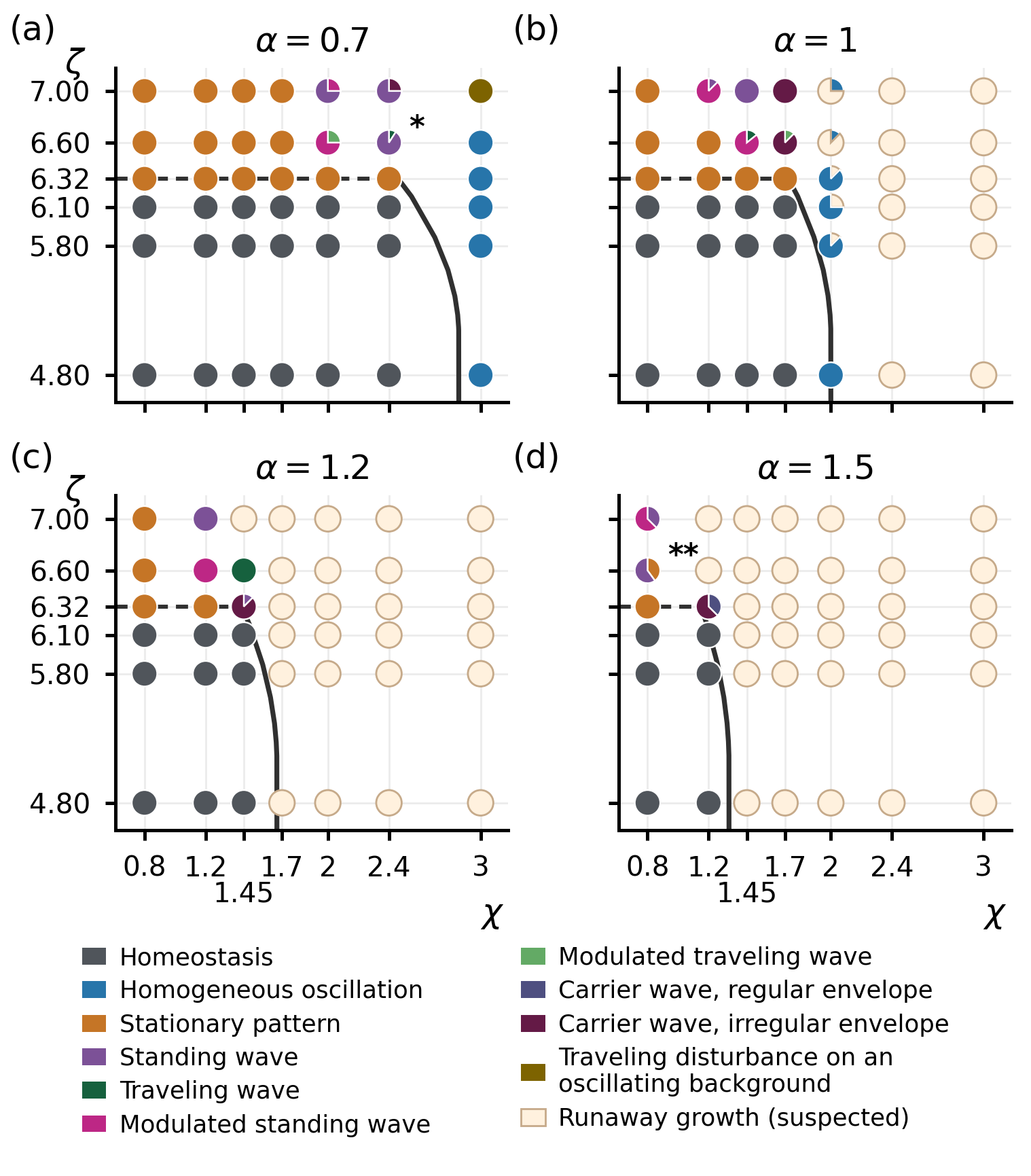}
\caption{Numerical state diagrams for $\alpha=0.7$ (a), $\alpha=1$ (b), $\alpha=1.2$ (c), and $\alpha=1.5$ (d). Each circle represents one sampled parameter point, and its sector angles give the fractions of independent initial conditions assigned to each outcome. Solid (dashed) lines: oscillatory (stationary) linear stability boundaries of homeostasis. Stars: centers of the local state diagrams shown in Fig.~\ref{fig:localstates}.}
 \label{fig:statediagram}
\end{figure}

In Figure~\ref{fig:statediagram}, we present state diagrams in the $(\chi,\zeta)$ plane for different values of $\alpha$. For each set of parameter values, we numerically integrated the full equations from eight different initial conditions, App.~\ref{app:numerics}. Solutions that passed our convergence criteria were classified automatically. If this classification was ambiguous or if a state had not converged, we inspected it visually.

We distinguish the following patterns, roughly in increasing order of complexity: homeostasis, spatially homogeneous oscillations, stationary spatially periodic patterns, standing waves, traveling waves, modulated standing waves, modulated traveling waves, carrier waves with regular or irregular envelopes, and traveling disturbances on an otherwise nearly homogeneous oscillating background. Representative examples of all classes except for modulated traveling waves and homogeneous oscillations with and without traveling disturbances are shown in Figs.~\ref{fig:spatialstates} and \ref{fig:additionalstates}. For modulated standing or traveling waves, the density minima and maxima are not spaced as regularly as for the carrier waves, and this spacing changes over time. Circles colored in cream indicate solutions that are suspected to exhibit runaway growth.

Our computations yielded homeostasis and stationary patterns predominantly at low $\chi$. For $\alpha=0.7$, homogeneous oscillations are frequent at high $\chi$, whereas standing waves and modulated dynamics occur mainly at intermediate $\chi$ and larger $\zeta$. As $\alpha$ increases, the oscillatory instability boundary moves toward smaller $\chi$, and states that we suspect to exhibit runaway growth appear at smaller $\chi$ as well. For several parameter sets, we observed different converged patterns from different initial conditions.

\begin{figure}[t]
\includegraphics[width=\linewidth]{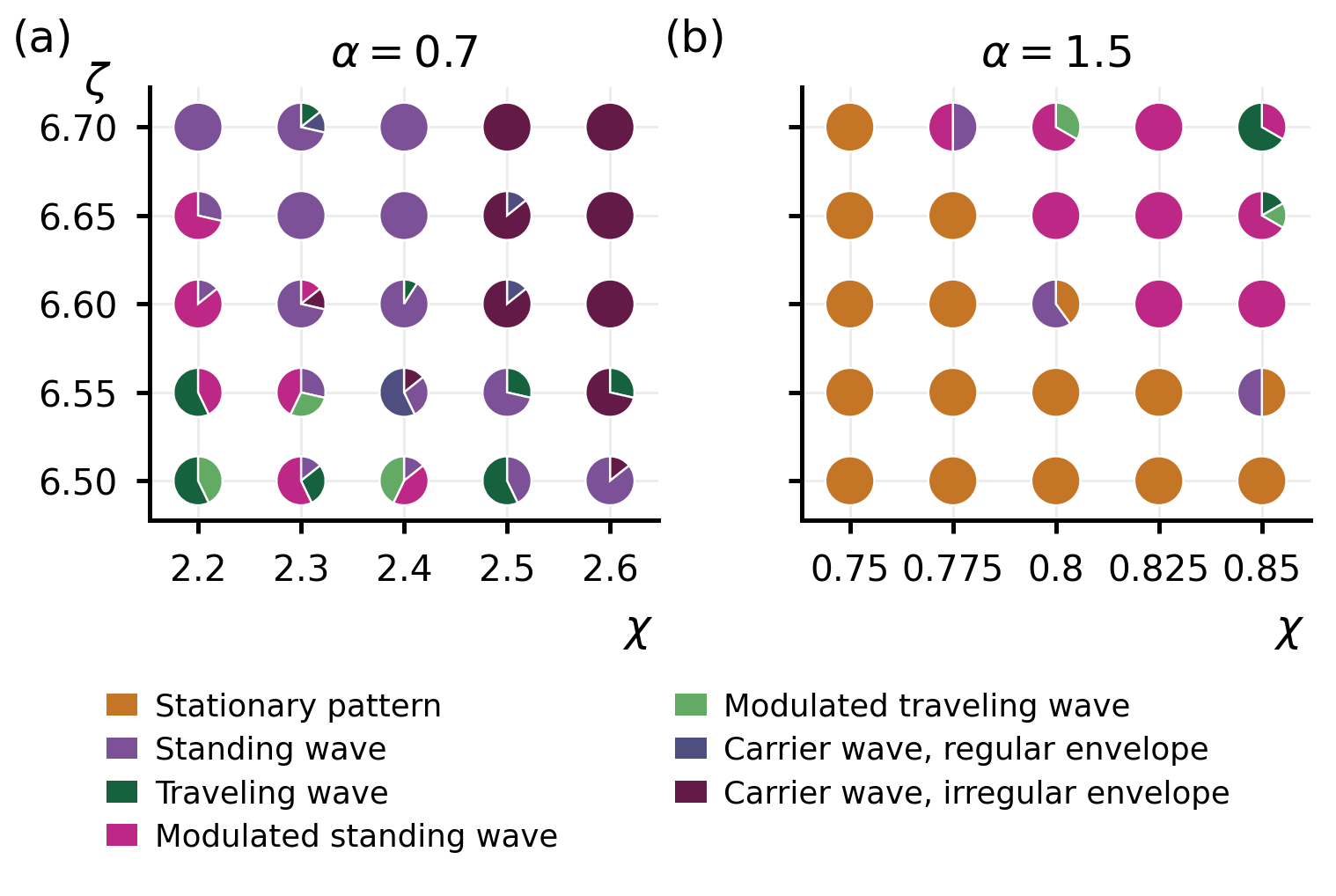}
\caption{Locally refined state diagrams.
(a) State diagram at $\alpha=0.7$ around $(\chi,\zeta)=(2.4,6.6)$. 
(b) State diagram at $\alpha=1.5$ around $(0.8,6.6)$.
Colors and sector angles have the same meaning as in Fig.~\ref{fig:statediagram}.}
\label{fig:localstates}
\end{figure}

To examine such coexistence more closely, we sampled two neighborhoods on finer grids in parameter space, Fig.~\ref{fig:localstates}. At $\alpha=0.7$, the region around $(\chi,\zeta)=(2.4,6.6)$ contains both standing and traveling waves, with dominant wave number $q=9\cdot2\pi/L$. Both outcomes occur at several neighboring parameter values, Fig.~\ref{fig:localstates}(a).

At $\alpha=1.5$, the local diagram is centered on a point where stationary and standing-wave patterns coexist. Above an approximate diagonal boundary running from large $\zeta$, small $\chi$ toward smaller $\zeta$, larger $\chi$, the standing waves appeared to be spatially modulated. Below this boundary, we obtained stationary patterns in the sampled neighborhood.

In the next section, we return to the coexistence of stationary patterns and standing waves near the meeting point of the two onset boundaries. We use a weakly nonlinear analysis to examine how the two modes compete there.

\section{Weakly nonlinear analysis of pattern competition}
\label{sec:amplitudes}
We examine how stationary patterns and standing waves compete near the meeting point of their onset boundaries. Interactions between stationary and oscillatory instabilities at finite wave numbers have been studied in reaction--diffusion systems, where they can produce modulated standing waves~\cite{Yang.2002}, and in coupled Swift--Hohenberg equations, where amplitude equations exhibit multistability through mutual suppression of stationary and traveling-wave modes~\cite{Becker.2018}. We retain the slowly varying mode amplitudes and take them to be uniform in space.

\subsection{Amplitude equations}

We start by deriving the amplitude equations for the meeting point $(\zeta_S,\Gamma_*)$ of Sec.~\ref{sec:meetingPoint}. There, the stationary modes have wave numbers $\pm q_S$. The oscillatory modes have angular frequency $\omega_H$ and wave numbers $\pm q_H$ with $q_H=q_H^*$ at the meeting point. Away from low-order spatial resonances, we write the leading perturbation as
\begin{align}
 \bm z={}&A_Se_Se^{\ii q_Sx}
 +A_+e_He^{\ii(q_Hx+\omega_Ht)}\nonumber\\
 &+A_-e_He^{\ii(-q_Hx+\omega_Ht)}+\text{c.c.},\label{eq:ansatz}
\end{align}
where $\bm z=(u,w)^T$ is the perturbation of $(\rho,c)=(1,1)$. The critical eigenvectors, evaluated at the meeting point, are
\begin{align}
 e_S&=\begin{pmatrix}1\\\chi/B(q_S)\end{pmatrix},\\
 e_H&=\begin{pmatrix}[B(q_H)+\ii\omega_H]/\chi\\1\end{pmatrix},
\end{align}
with $B(q)$ given by Eq.~\eqref{eq:B}. The magnitude and phase of $A_S$ set the amplitude and position of the stationary pattern, while $A_+$ and $A_-$ are the amplitudes of the counterpropagating waves.

The magnitude equations for $S=|A_S|$ and $H_\pm=|A_\pm|$ follow from the projection detailed in App.~\ref{app:projection},
\begin{align}
\dot S&=\mu_SS-G_SS^3-h_S(H_+^2+H_-^2)S,\label{eq:ampS}\\
\dot H_\pm&=\mu_HH_\pm-G_HH_\pm^3-G_\times H_\mp^2H_\pm -h_HS^2H_\pm.\label{eq:ampH}
\end{align}
The coefficients $G_S$ and $G_H$ govern self-saturation, and $G_\times$ couples the counterpropagating waves. For $h_S,h_H>0$, stationary and oscillatory order suppress each other. The imaginary parts of the cubic projections enter only the phase equations.

The growth rates $\mu_S$ and $\mu_H$ at the critical wave numbers follow from the dispersion relation~\eqref{eq:disp}. To first order in the departures from $(\zeta_S,\Gamma_*)$, with the other
parameters fixed, they are
\begin{align}
\mu_S&\simeq
\frac{B(q_S)q_S^2(\zeta-\zeta_S)}{[1+\ell^2q_S^2][B(q_S)-\Gamma_*]},
\label{eq:unfoldingS}\\
\mu_H&\simeq\frac12\left[
\Gamma-\Gamma_*+ \frac{q_H^2(\zeta-\zeta_S)}{1+\ell^2q_H^2}\right].
\label{eq:unfoldingH}
\end{align}

The numerical values of the reference cubic coefficients are listed in Table~\ref{tab:cubic}, and the case of spatial resonance, $q_S=2q_H$, is discussed in
Appendix~\ref{app:resonance}.
\begin{table}[t]
\caption{Cubic coefficients evaluated at the continuous-wave-number meeting point for the reference parameters in Table~\ref{tab:parameters}.}
 \label{tab:cubic}
 \small
 \setlength{\tabcolsep}{4pt}
 \renewcommand{\arraystretch}{1.25}
 \begin{ruledtabular}
 \begin{tabular}{@{}c l r@{}}
 Coefficient & Role & Value \\
 \hline
 $G_S$ & \tablemeaning{Stationary-mode\\self-saturation} & $21.702708$ \\[6pt]
 $G_H$ & \tablemeaning{Traveling-wave\\self-saturation} & $3.522039$ \\[6pt]
 $G_\times$ & \tablemeaning{Competition of\\counterpropagating waves} & $0.388130$ \\[6pt]
 $h_S$ & \tablemeaning{Suppression of stationary\\order by oscillations} & $55.237102$ \\[6pt]
 $h_H$ & \tablemeaning{Suppression of oscillations\\by stationary order} & $1.511269$ \\
 \end{tabular}
 \end{ruledtabular}
\end{table}

\subsection{Stationary patterns, traveling waves, and standing waves}

We now study the stationary, traveling-wave, and standing-wave branches separately. For a pure stationary pattern, $H_+=H_-=0$, and Eq.~\eqref{eq:ampS} gives
\begin{equation}
S^2=\frac{\mu_S}{G_S}.
\label{eq:stationaryamp}
\end{equation}
For $G_S>0$, the branch emerges supercritically and is stable against changes of its own amplitude for $\mu_S>0$. We discuss its stability against oscillatory perturbations below.

In the oscillatory sector $S=0$, a traveling wave has $H_+^2=\mu_H/G_H$ and $H_-=0$, or the reflected counterpart. For $\mu_H>0$ and $G_H>0$, its amplitude is stable against changes in the same component. The counterpropagating component grows at rate $\mu_H(1-G_\times/G_H)$ and therefore decays if $G_\times>G_H$.

For a standing wave, the counterpropagating amplitudes are equal,
\begin{equation}
 H_+^2=H_-^2=\frac{\mu_H}{G_H+G_\times}.
\end{equation}
For $\mu_H>0$ and $G_H+G_\times>0$, perturbations of the common amplitude decay. Perturbations that increase one component at the expense of the other decay if $G_H>G_\times$. This is the complementary selection criterion to that of the traveling waves. At the reference point, $G_\times/G_H\simeq0.110$, so standing waves are stable to amplitude perturbations within the oscillatory sector.

At $\alpha=1.2$, the homogeneous Hopf bifurcation is subcritical, Sec.~\ref{sec:spatiallyHomDyn}. To see how criticality changes at finite wave number, we evaluate the cubic coefficients along the oscillatory onset boundary~\eqref{eq:pH}--\eqref{eq:GammaH} in $(\zeta,\Gamma)$, holding the other parameters fixed. With increasing $\zeta$ along this boundary, the standing-wave branch becomes supercritical when $G_H+G_\times$ changes sign at $\zeta\simeq5.282$ ($q_H\simeq0.272$), and the traveling-wave branch becomes supercritical when $G_H$ changes sign at $\zeta\simeq5.894$ ($q_H\simeq0.562$). In the cubic equations, the traveling waves are stable within the oscillatory sector between the latter crossing and $G_H=G_\times$ at $\zeta\simeq6.151$ ($q_H\simeq0.643$). The standing wave is supercritical but unstable to an amplitude imbalance up to this last crossing, and stable within the oscillatory sector beyond it.

\subsection{Mixed states and bistability}
We next allow the stationary pattern to interact with the standing wave. On the invariant subspace $H_+=H_-$, we write the magnitude equations in terms of $I=S^2$ and $J=H_+^2+H_-^2$, the squared magnitude of the stationary mode and the sum of the squared magnitudes of the two counterpropagating modes, respectively. We also introduce $g_{\rm SW}=(G_H+G_\times)/2$. Then
\begin{align}
 \dot I&=2I(\mu_S-G_SI-h_SJ),\label{eq:I}\\
 \dot J&=2J(\mu_H-h_HI-g_{\rm SW}J).\label{eq:J}
\end{align}
Positive $G_S$ and $g_{\rm SW}$ provide self-saturation, and positive $h_S$ and $h_H$ describe mutual suppression. A mixed stationary state of Eqs.~\eqref{eq:I} and \eqref{eq:J} has $I,J>0$. To leading order, it describes a superposition of the stationary and standing-wave components throughout the domain.

\begin{figure}[t]
 \includegraphics[width=\linewidth]{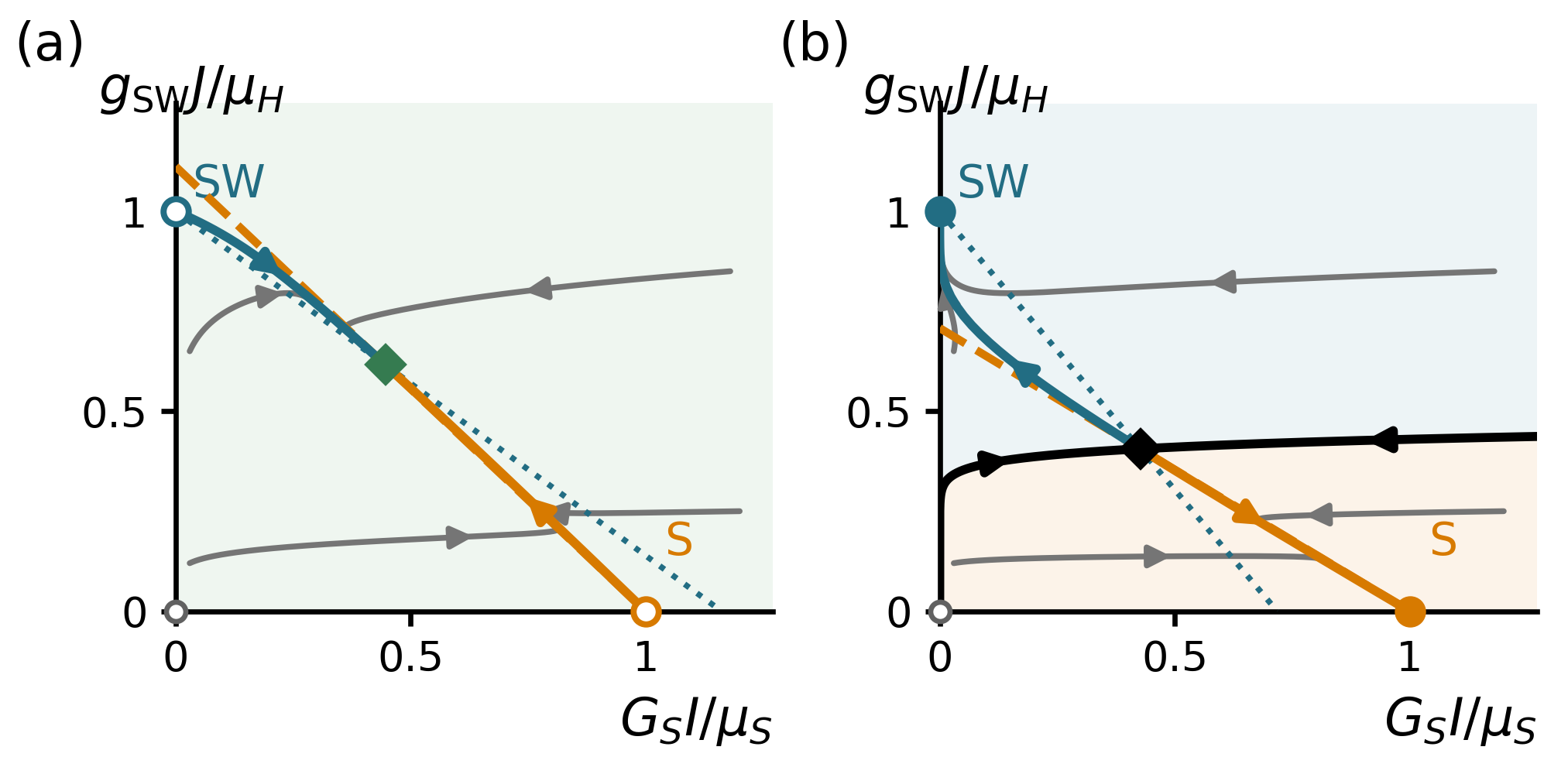}
\caption{Phase portraits in the $(I,J)$ plane for $\alpha=1.2$.
(a) Stable mixed state for $\beta=3.3$ and $\mu_H/\mu_S=0.14$.
(b) Bistability of the stationary pattern (S) and standing wave (SW) for $\beta=2$ and $\mu_H/\mu_S=0.05$. Solid black curve: stable manifold of the mixed saddle; gray curves: example trajectories; dashed orange (dotted blue) curve: $\dot I=0$ ($\dot J=0$) nullcline. Other parameters as in Table~\ref{tab:parameters}.}
\label{fig:intensitybasin}
\end{figure}

Writing
\begin{align}
\Delta_{\rm SW}=G_S(G_H+G_\times)-2h_Sh_H,\label{eq:delta}
\end{align}
the mixed stationary state for $\Delta_{\rm SW}\ne0$ is given by
\begin{align}
I&=2\frac{g_{\rm SW}\mu_S-h_S\mu_H}{\Delta_{\rm SW}},\\
J&=2\frac{G_S\mu_H-h_H\mu_S}{\Delta_{\rm SW}}.\label{eq:mixed}
\end{align}
The mixed state exists when both expressions are positive. For $G_S,g_{\rm SW}>0$, it is attracting in the $(I,J)$ plane if $\Delta_{\rm SW}>0$, as in Fig.~\ref{fig:intensitybasin}(a), and a saddle if $\Delta_{\rm SW}<0$. The sign of $\Delta_{\rm SW}$ indicates whether self-saturation or mutual suppression dominates. Stability against an imbalance of the counterpropagating components additionally requires $G_H>G_\times$. The parameter regions containing mixed states in the cubic analysis are narrow for the cases considered here, and we do not pursue these states further in the full equations.

For positive $G_S,g_{\rm SW},h_S,h_H$, the saddle case can support two stable pure states in the $(I,J)$ plane. On the stationary branch~\eqref{eq:stationaryamp}, a small oscillatory perturbation grows at rate $\mu_H-h_H\mu_S/G_S$. Conversely, a standing wave admits a stationary perturbation with rate 
\begin{equation}
\mu_S-2h_S\mu_H/(G_H+G_\times).
\label{eq:statPertGrowth}
\end{equation} 
With $\mu_S>0$, both pure states suppress their competitor when
\begin{equation}
 \frac{G_H+G_\times}{2h_S}<\frac{\mu_H}{\mu_S}<\frac{h_H}{G_S}.\label{eq:window}
\end{equation}
The interval is nonempty precisely when $\Delta_{\rm SW}<0$. The mixed saddle then lies between the pure states, and its stable manifold separates their basins in the $(I,J)$ plane, Fig.~\ref{fig:intensitybasin}(b). In the three-magnitude system, the standing wave must also satisfy $G_H>G_\times$. Thus bistability arises from mutual suppression even though both primary bifurcations are supercritical. Using the coefficients evaluated at the continuous-wave-number meeting point, Table~\ref{tab:cubic}, we obtain $\Delta_{\rm SW}\simeq-82.1$, and the cubic equations give bistability for $0.0354<\mu_H/\mu_S<0.0696$. 

\begin{figure}[t]
\includegraphics[width=\linewidth]{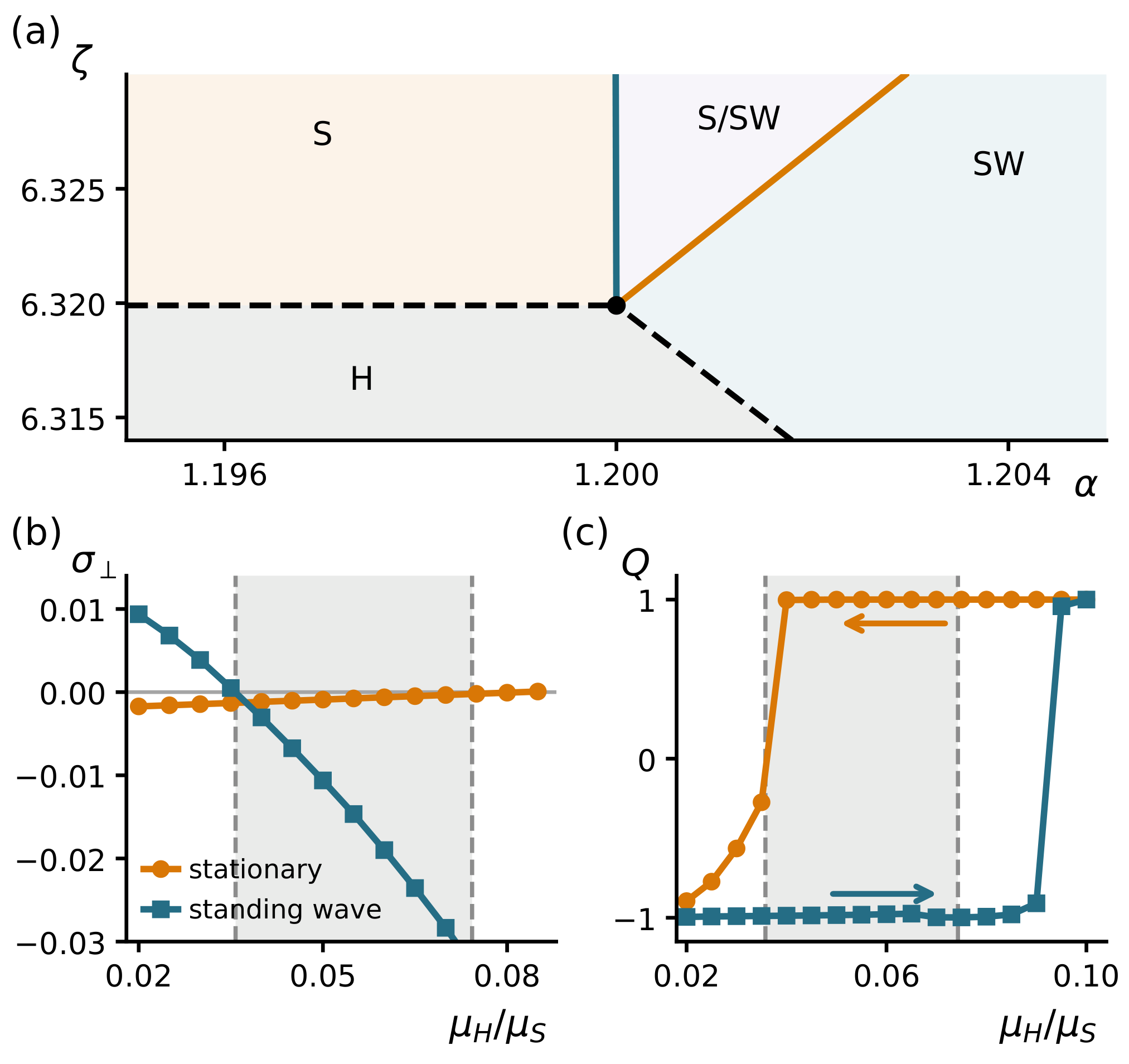}
\caption{Near-onset pattern selection.
(a) Stability regions of the cubic amplitude equations at $\chi\simeq1.43516$ and $\beta=2$. Gray: stable homeostasis (H); orange: stable stationary pattern (S); blue: stable standing wave (SW); purple: bistability (S/SW). Dashed lines: linear onset; solid orange (blue) line: loss of stability to the competing mode on the stationary (standing-wave) branch. Dot: meeting point.
(b) Growth rate $\sigma_\perp$ of the competing mode in the full equations. 
(c) Continuation in both directions, with $Q=(A_H-A_S)/(A_H+A_S)$, where $A_S$ is the time-averaged magnitude of the stationary density Fourier mode and $A_H$ is the root-mean-square magnitude of the oscillatory density Fourier mode. 
Gray shading: bistability interval of the cubic equations evaluated at the $L=20\pi$ meeting point. }
 \label{fig:selection}
\end{figure}

Figure~\ref{fig:selection}(a) shows the stability regions of the cubic amplitude equations in the $(\alpha,\zeta)$ plane at fixed $\chi=\Gamma_*/1.2$ and $\beta=2$. The cubic coefficients are evaluated at the continuous-wave-number meeting point $(\alpha_*,\zeta_*)\simeq(1.2,6.32)$, and the linear growth rates are expanded to first order about that point. 

We briefly illustrate how the form of the effective pressure law affects wave selection and bistability near the meeting point within the weakly nonlinear analysis. At the meeting point, matching $\Pi_{\rm eff}'(1)$ and $\Pi_{\rm eff}''(1)$ to the reference law~\eqref{eq:p} preserves the linear and quadratic pressure contributions to the perturbation equations, whereas the value $\Pi_{\rm eff}(1)$ is irrelevant because only pressure gradients enter the dynamics. For a pressure law smooth near homeostasis, the cubic coefficients therefore differ only through $\Pi_{\rm eff}'''(1)$.

At the reference slope $\Pi_{\rm eff}'(1)\simeq-2.319901$ and curvature $\Pi_{\rm eff}''(1)=4$, the matched $(m,n)=(3,1)$ law retains supercritical stationary and oscillatory branches and favors standing waves. The interval of bistability for spatially uniform amplitudes widens slightly to $0.0323<\mu_H/\mu_S<0.0701$. For $(m,n)=(4,3)$, the primary branches also remain supercritical, and $G_\times>G_H$ favors traveling waves. The stationary pattern and either traveling-wave direction are stable to spatially uniform amplitude perturbations when $0.0268<\mu_H/\mu_S<0.0707$. Hence, bistability depends on the effective pressure and can extend over a wider interval of $\mu_H/\mu_S$ than for our reference law. 

\subsection{Comparison with full-equation solutions}

To compare with the full-equation simulations on the periodic interval $L=20\pi$, we evaluate the cubic coefficients at the meeting point of the allowed modes $q_S=1$ and $q_H=0.7$. In the full equations, the standing wave loses stability to a stationary perturbation at $\mu_H/\mu_S\simeq0.0357$, close to the cubic boundary. The stationary pattern loses stability to an oscillatory perturbation at $\mu_H/\mu_S\simeq0.0823$, so it remains stable over a wider range than the cubic equations indicate, Fig.~\ref{fig:selection}(b).

To examine how the system switches between the two patterns, we vary $\chi$ stepwise in both directions, following the stationary pattern as $\mu_H/\mu_S$ increases and the standing wave as it decreases. At each step, we use the final state from the preceding step as the initial condition and add a small perturbation in the competing mode. The resulting switching loop is shown in Fig.~\ref{fig:selection}(c).

The amplitude equations describe modes with fixed wave numbers and spatially uniform amplitudes. Their stability criteria therefore apply to spatially uniform perturbations of the retained amplitudes. Competition between different stationary or breathing wavelengths, the relative-periodic states found farther from onset, and stability to spatial sidebands require separate analysis.

When $q_S=2q_H$, quadratic terms couple the critical modes and change their phase dynamics. Appendix~\ref{app:resonance} gives the symmetry-allowed terms for this resonant case.

\subsection{Relative and absolute rates of signal change}
\label{sec:relative-absolute}

\begin{figure}[t]
 \includegraphics[width=\linewidth]{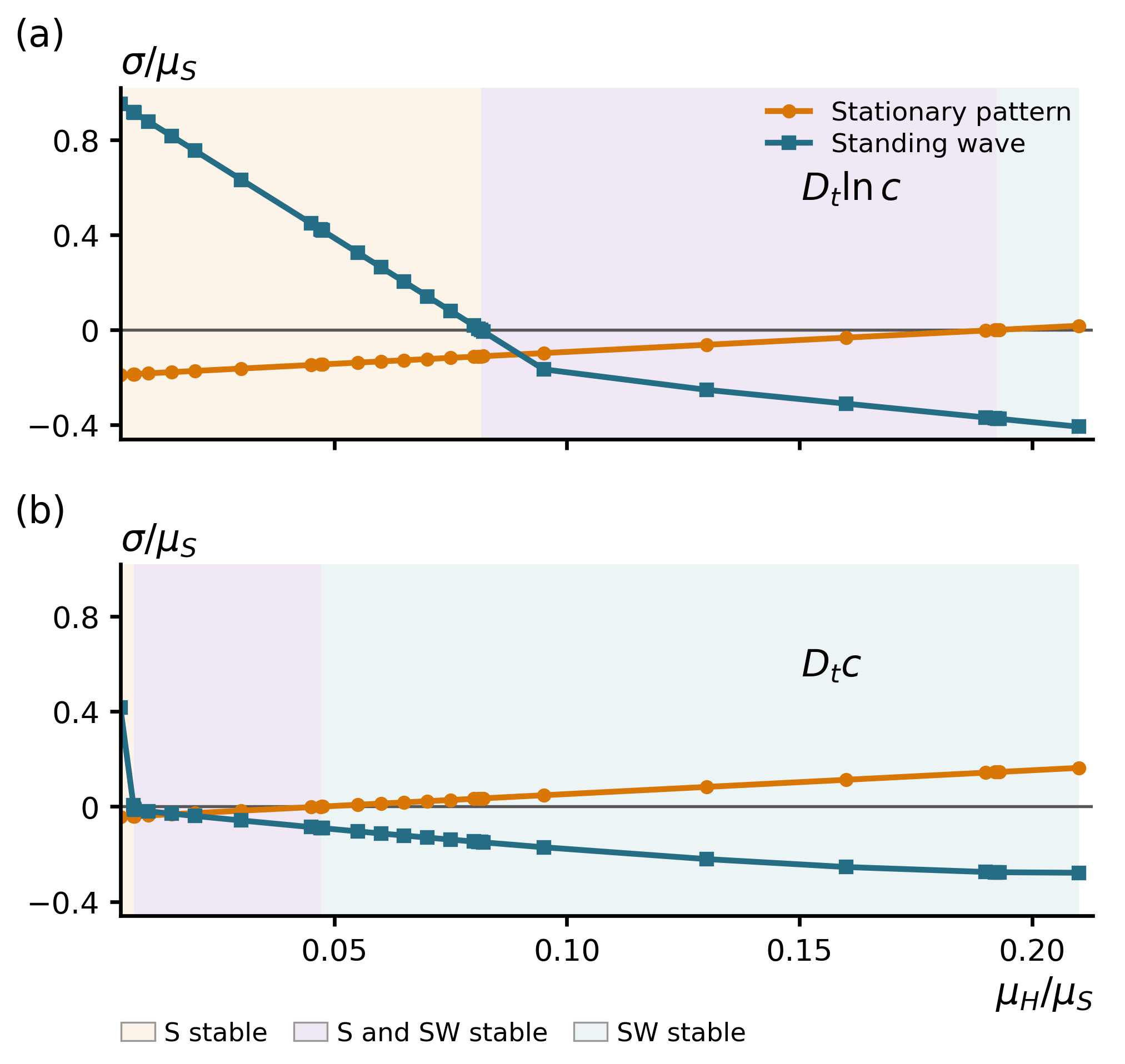}
 \caption{Stability of stationary patterns (S) and standing waves (SW) for (a) fractional-rate renewal, $g(c)=1/c$, and (b) absolute-rate renewal, $g(c)=1$, at matched parameters. The vertical axis shows the largest nonneutral growth rate $\sigma$, normalized by $\mu_S$. Symbols: numerical results; lines: guides to the eye; shading: locally stable states. Parameters are $\alpha=0.7$, $\beta=2.35$, $D=0.033$, $\ell^2=0.027$, $k=\kappa=1$, $L=20\pi$, and $\zeta=6.760941$, which is $5\times10^{-5}$ above the stationary onset for $q_S=1$. Variation of $\mu_H/\mu_S$ was obtained by varying $\chi$. The figure was plotted from the numerical stability data using scripts developed with AI assistance.}
\label{fig:relative-absolute}
\end{figure}

We finally compare the two rate-dependent renewal laws introduced in Sec.~\ref{sec:system}, fractional-rate sensing, $g(c)=1/c$, and absolute-rate sensing, $g(c)=1$. Specifically, we consider $\alpha=0.7$, where both laws admit a stationary pattern and a standing wave near onset. For each law, we compute the stationary solution and the periodic standing wave on the same domain and determine their stability from the linearized dynamics about the respective solution. We compute eigenvalues for the stationary pattern and Floquet exponents for the standing wave, excluding the neutral modes. Varying $\chi$ at fixed contractility changes the ratio $\mu_H/\mu_S$ of the growth rates at homeostasis. Since $g(1)=1$ for both laws, their linearizations about homeostasis, and hence their dispersion relations, are identical at every point along this comparison. The results are summarized in Fig.~\ref{fig:relative-absolute}.

The two sensing laws select different locally stable patterns in the interval $0.0472\lesssim \mu_H/\mu_S\lesssim0.0815$, where the stationary pattern is stable and the standing wave unstable for fractional sensing, whereas their stability is reversed for absolute sensing. At a representative point within this interval, we verified the opposite stability under increased spatial and temporal resolution and on a larger domain $L=100\pi$. This reversal reflects a shift of the stability boundaries: with increasing $\mu_H/\mu_S$, both laws exhibit the same sequence of a stable stationary pattern, bistability, and a stable standing wave, but the corresponding intervals occur at different values of $\mu_H/\mu_S$.

\section{Discussion}
\label{sec:discussion}

We studied an active fluid whose renewal is controlled by changes in the activity of a regulatory signal, focusing on control by fractional changes. The feedback between density and regulatory activity can generate oscillations in a spatially uniform fluid. In the absence of this coupling, both variables relax to their stationary values. In the presence of active contractile stress, stationary patterns and standing waves can both be stable at the same parameters on a finite periodic domain. Within this bistable regime, the initial state determines which pattern emerges.

Earlier continuum models have identified other mechanisms for spontaneous oscillations in active matter. Kumar et al.\ obtained pulsatile patterns in an active fluid in which two advected chemical species regulate active stress~\cite{Kumar:2014fx}. Standing and traveling mechanochemical waves also arise when a chemical regulator controls active stress in a poroelastic model of the cytoplasm~\cite{Radszuweit:2013ku}. Motor binding and unbinding can generate spontaneous oscillations and contraction waves in models of muscle fibres~\cite{Gunther.2007}, as well as oscillations in a continuum description of an isotropic active gel~\cite{Banerjee:2011ks}. Oscillations can also arise when a renewing contractile material pulls against an elastic element~\cite{Dierkes:2014kl}. In our description, the feedback acts on renewal and can generate oscillations even in the absence of spatial flows.

Some trajectories in the numerical survey remain unresolved even after long integrations. Continuing the stationary and time-periodic solutions of the full equations and computing their stability would help delineate regions of bistability and determine how the periodically varying patterns found farther from onset arise. In a reaction--diffusion system, numerical continuation has revealed branches of localized breathing states and mixed oscillatory states near the interaction of a stationary finite-wavelength instability and a homogeneous Hopf instability~\cite{Saadi.2025}.

We have treated the regulatory activity $c$ as an intensive field that is advected with the material. If the regulator were instead a conserved or approximately conserved concentration, its transport equation would contain the additional term $-c\nabla\cdot\bm v$. Mechanical deformation would then directly change the local signal level and hence its fractional rate of change. It is left for future work to determine how this additional coupling modifies the oscillatory instability and the competition between stationary and time-dependent patterns.

In two dimensions, modes with different orientations can compete. One could also ask how renewal regulated by fractional signal changes interacts with orientational order and the associated anisotropic active stress. The renewal rate already affects the organization of topological defects in compressible active polar and nematopolar fluids~\cite{Dumoulin.2026,Dinelli.2026}. These extensions would bring the analysis closer to the geometry and mechanics of the actin cortex and tissue layers.

The actomyosin cortex offers a setting in which to test the proposed feedback. In the early \textit{Caenorhabditis elegans} embryo, pulsatile RhoA activity drives myosin recruitment, and an independent RhoA oscillator paces the myosin pulses~\cite{Nishikawa.2017}. Measurements of Dpp signaling in the developing fly wing and eye motivate considering fractional signal changes at the tissue scale~\cite{Wartlick:2011by,Wartlick.2014}.

A direct test of the renewal law would measure how net production per unit material responds to a changing signal. At a fixed signal level, one could vary the rate of change and determine the corresponding renewal response, and then repeat the measurement at different baseline levels. Fractional-rate sensing implies a response to the absolute rate that decreases with increasing baseline signal, whereas absolute-rate sensing does not. Tracking cells or cortical material through a stationary signal gradient would additionally test whether motion through an inhomogeneous signal contributes to the sensed rate, while perturbing density and monitoring the subsequent signal response would probe the reciprocal feedback.

More broadly, our results suggest that the way a material senses a biochemical signal can matter as much as the signal level itself. Renewal controlled by fractional and absolute rates of signal change can have identical linear dynamics near homeostasis and yet select different nonlinear states. Rate-dependent regulation therefore provides a route to reorganize an active material without changing the instabilities from which its patterns emerge. Exploring such regulation in more complex active materials may reveal further ways in which biochemical dynamics and material transport cooperate to select collective states.

\begin{acknowledgments}
The author thanks Mathieu Dedenon, Alberto Dinelli, Ludovic Dumoulin, Arghyadip Mukherjee, and Jacques Rougemont for discussions and helpful comments on the manuscript and gratefully acknowledges support from the Swiss National Science Foundation through grant number 200020E\_219164. Numerical solutions of the dynamic equations were performed at the University of Geneva’s Baobab HPC cluster. 
\end{acknowledgments}

\textbf{Data Availability.}
The simulation code, numerical settings, and figure data in the
reproducibility archive will be made publicly available on Zenodo
upon publication~\cite{zenodolink}.

\textbf{AI Use Disclosure.} I used OpenAI's GPT-6.2 Sol in ChatGPT Work Mode to assist with scientific drafting, checks of derivations and numerical results, and the development and debugging of simulation, analysis, and plotting scripts. I directed the calculations, reviewed the resulting code and outputs, and checked the reported results against the deposited numerical data and, where applicable, analytical results and numerical refinement tests.

\appendix

\section{Global analysis of the homogeneous equations}\label{app:compact}
We compactify the positive phase plane to identify the boundary fixed points and
connections of Sec.~\ref{sec:globalhom}. We then use reciprocal variables to
compute the interior connection and its limit as $\alpha\to1^+$.

\subsection{Constructing the compactified phase plane}
For the compactification of phase space, we separate the overall size of the fields from their relative contributions. Explicitly, we set
\begin{align}
 R_c&=\frac{R}{1+R+C},\\
 C_c&=\frac{C}{1+R+C}.
\end{align}
Writing $q=1-R_c-C_c$, we have $R=R_c/q$ and $C=C_c/q$. Finite positive $R$ and $C$ map onto the interior of the triangle $R_c>0$, $C_c>0$, $q>0$. The edge $q=0$ represents infinity, with position along it recording the relative contributions of the two fields.

Setting $F=q^2\dot R$ and $G=q^2\dot C$ gives the polynomials
\begin{align}
 F&=\alpha R_c(\chi R_c-C_c)+[\alpha(1-\chi)-k]R_c q+kq^2,\\
 G&=C_c(\chi R_c-C_c)+(1-\chi)C_c q.
\end{align}
In the equations for $\dot R_c$ and $\dot C_c$, a common factor $1/q$ is removed by introducing the auxiliary time $s$ via
\begin{equation}
\frac{ds}{dt}=\frac1q.
\label{eq:compacttime}
\end{equation}
The resulting equations extend regularly to $q=0$,
\begin{align}
\frac{dR_c}{ds}&=(1-R_c)F-R_cG,\\
\frac{dC_c}{ds}&=(1-C_c)G-C_cF.
\end{align}
Since $dq/ds=-q(F+G)$, the edge $q=0$ is invariant under the compactified dynamics.

For $q>0$, this time change preserves the paths and their direction. Physical time is recovered from
\begin{equation}
 t(s)-t(s_0)=\int_{s_0}^{s}q(\sigma)\,d\sigma.
\end{equation}
The convergence of this integral distinguishes finite- from infinite-time divergence as $q\to0$.

To determine the boundary flow used in the trajectory matching, we set $q=0$, so that $C_c=1-R_c$. The compact equations then reduce to
\begin{align}
\frac{dR_c}{ds}&=(\alpha-1)R_c(1-R_c)[(\chi+1)R_c-1].
\end{align}
The three zeros are the boundary fixed points $P_C$, $P_R$, and $P_b$ defined in Sec.~\ref{sec:globalhom}. For $\alpha>1$ and $\chi>0$, the right-hand side is negative between $P_C$ and $P_b$. This supplies the boundary connection from $P_b$ to $P_C$ used below.

Linearization of the compact equations at $P_R$ gives the eigenvalues $-\alpha\chi$ and $-(\alpha-1)\chi$. At $P_b$, the eigenvalues are $0$ and $(\alpha-1)\chi/(1+\chi)$. At $\alpha=1$, the boundary equation vanishes identically. The corresponding limit is treated in App.~\ref{app:globalaeqone}.

\subsection{Computing the global transition point}
For fixed $k>0$ and $\alpha>1$, we locate $\Gamma_g(\alpha,k)$ by matching the interior trajectories leaving $P_C$ and approaching $P_b$. When they coincide, the interior connection closes the loop with the return trajectory along $q=0$.

For the matching, we use the reciprocal variables of Eq.~\eqref{eq:homreciprocalvars}, $U=q/C_c$ and $V=R_c/C_c$. They place $P_C$ at $(0,0)$ and $P_b$ at $(0,\chi^{-1})$.

For general $\alpha$, their dynamics in physical time is governed by
\begin{align}
 \dot U&=1+(\chi-1)U-\chi V,
 \label{eq:reciprocalu}\\
 \dot V&=k(U-V)-(\alpha-1)V\frac{\dot U}{U}.
\end{align}
For $\chi>0$, we eliminate $V$ and obtain the exact scalar equation
\begin{align}
\ddot U&=\left[\alpha\chi-\alpha-k+\frac{\alpha-1}{U}\right]\dot U
-(\alpha-1)\frac{\dot U^2}{U}-k(U-1).
\label{eq:reciprocalscalar}
\end{align}
The inverse transformation can be written as
\begin{align}
C&=U^{-1},\\
R&=\frac{1+(\chi-1)U-\dot U}{\chi U}.
\label{eq:reciprocalR}
\end{align}
We retain only $U>0$ and positive values of the numerator in Eq.~\eqref{eq:reciprocalR}.

On the trajectory leaving $P_C$, $C\to\infty$ and $R/C\to0$. The leading equations are
\begin{align}
\dot C&\simeq-C^2,\\
\dot R&\simeq k-\alpha RC.
\end{align}
Their leading-order solution is
\begin{align}
R&=A C^\alpha+\frac{k}{(\alpha+1)C},
\end{align}
where $A$ is an integration constant. For $\alpha>1$, the first term is incompatible with $R/C\to0$ unless $A=0$. The trajectory leaving $P_C$ therefore satisfies $R\sim\frac{k}{(\alpha+1)C}$. Expanding $R=\frac{k}{\alpha+1}U+O(U^2)$ in Eq.~\eqref{eq:reciprocalR}, we obtain
\begin{align}
 \dot U&=1+(\chi-1)U-\frac{\chi k}{\alpha+1}U^2+O(U^3).
 \label{eq:outgoinginfinity}
\end{align}
On the trajectory approaching $P_b$, $U\to0$ and $V\to1/\chi$, so $\dot U\to0$. Substituting $\dot U=aU+bU^2+O(U^3)$ into Eq.~\eqref{eq:reciprocalscalar}, and matching the constant and linear terms in $U$, gives
\begin{equation}
\dot U=-\frac{k}{\alpha-1}U +\frac{k[k+(\alpha-1)(\alpha\chi-1)]}{(\alpha-1)^3}U^2 +O(U^3).
\label{eq:incominginfinity}
\end{equation}
Thus $U$ decays exponentially, and the original fields diverge only as $t\to\infty$, with $C/R\to\Gamma/\alpha$ and the growth law in Eq.~\eqref{eq:balancedgrowth}.

Equations~\eqref{eq:outgoinginfinity} and \eqref{eq:incominginfinity} supply $\dot U$ at small positive $U$ for the two integrations. We integrate the outgoing trajectory forward in physical time to its descending crossing of $U=1$. For the incoming trajectory, we use $p(U)=\dot U<0$ and integrate the equation for $p$ from small $U$ to $U=1$, using $\ddot U=p\,dp/dU$ in Eq.~\eqref{eq:reciprocalscalar}. We vary $\Gamma$ at fixed $\alpha$ and $k$ to match the two values of $\dot U$ at $U=1$. For the points in Fig.~\ref{fig:globalhom}(a), a check with smaller starting values of $U$ and tighter tolerances gives a mismatch below $10^{-10}$.

\subsection{The singular limit at \texorpdfstring{$\alpha=1$}{alpha=1}}
\label{app:globalaeqone}
At $\alpha=1$, Eq.~\eqref{eq:reciprocalscalar} reduces to
\begin{equation}
\ddot U+d\dot U+k(U-1)=0,
\label{eq:reciprocallinear}
\end{equation}
where $d=k+1-\chi$. In the limit $\alpha\to1^+$, the outgoing branch from $P_C$ is specified by $U(0)=0$ and $\dot U(0)=1$, as follows from Eq.~\eqref{eq:outgoinginfinity}. The equation is regular at $U=0$, so these data determine the limiting trajectory. In the relevant underdamped regime, $0\le d<2\sqrt{k}$, its solution is
\begin{align}
U(t)&=1+e^{-dt/2}\left[-\cos(\omega t) +\tfrac{1-d/2}{\omega}\sin(\omega t)\right]
\label{eq:grazingsolution}
\end{align}
with $\omega=\sqrt{k-d^2/4}>0$. At the limiting transition, the first minimum after the trajectory leaves $U=0$ satisfies $U(t_*)=0$ and $\dot U(t_*)=0$. This is the grazing condition at $P_b=(0,\chi^{-1})$. For $k=1$, it gives $t_*\simeq5.47802$ and $d_g\simeq0.115658$, hence $\lim_{\alpha\to1^+}\Gamma_g(\alpha,1) \simeq1.88434$, consistent with the continuation results.

\section{Numerical methods and state identification}
\label{app:numerics}
In this appendix, we provide details of the numerical computations. GPT-6.2 Sol in ChatGPT Work Mode assisted in developing and checking the numerical stability and analysis scripts. The scripts, numerical settings, and supporting data are available in Ref.~\cite{zenodolink}.

\subsection{Spatial discretization and time integration}
For the fractional law $g(c)=1/c$, we numerically solve the dimensionless equations~\eqref{eq:rho}–\eqref{eq:v} in one spatial dimension on a periodic interval of length $L$. We use Eq.~\eqref{eq:c} to eliminate $\Dt\ln c$ from Eq.~\eqref{eq:rho} and write the resulting equations in terms of $\rho$ and $y=\ln c$. With $\nabla^2c/c=\nabla^2y+|\bm\nabla y|^2$, the evolution equations become
\begin{align}
 \partial_t\rho={}&-\bm\nabla\cdot(\rho\bm v)+D\nabla^2\rho-k(\rho-1)\nonumber\\
 &+\alpha\rho\bigl[\nabla^2y+|\bm\nabla y|^2+1-e^y+\chi(\rho-1)\bigr],\\
 \partial_ty={}&-\bm v\cdot\bm\nabla y+\nabla^2y+|\bm\nabla y|^2
 +1-e^y+\chi(\rho-1).
\end{align}
For the absolute-rate comparison in Sec.~\ref{sec:relative-absolute}, we use the same variable $y$; the renewal term in the density equation is then multiplied by $e^y$.
Force balance is solved explicitly for the velocity Fourier modes,
\begin{align}
 \bm v_{\bm q}&=-\frac{\ii\bm q}{1+\ell^2q^2}
 \bigl[\beta(\rho^2)_{\bm q}+(-\zeta+\kappa q^2)\rho_{\bm q}\bigr].
\end{align}
Here, an index $\bm q$ indicates the Fourier component with wave vector $\bm q$.

We discretize space using a Fourier pseudospectral method, retaining modes $q_m=2\pi m/L$ with $|m|\le\lfloor N/3\rfloor$, where $N$ is the number of grid points. Nonlinear terms are evaluated in real space and projected onto the retained Fourier band. 

The near-onset branch calculations and their continuation use a fixed-step Crank--Nicolson/Adams--Bashforth discretization of the coupled linear operator and nonlinear remainder. For the state-space exploration, we use a second-order, one-step implicit--explicit method with adaptive time steps. Diagonal stabilizing terms are added to the implicit operator and subtracted from the explicit remainder, leaving the semidiscrete equations unchanged. Each trial macro-step is computed once with step size $h$ and twice with step size $h/2$. When a trial step is accepted, we retain the result of the two half steps and estimate its local error as one third of its difference from the full-step result.

Time-step acceptance uses relative and absolute tolerances, $\varepsilon_{\rm rel}$ and $\varepsilon_{\rm abs}$, applied to $z=(\rho-1,y)$. The relative tolerance scales the allowed error with the field amplitude, while the absolute tolerance and amplitude floor keep the error scale finite near zero. For component $a$ at grid point $j$, the error scale is
\begin{equation}
 s_{aj}=\varepsilon_{\rm abs}+\varepsilon_{\rm rel}
 \max\bigl\{10^{-2},|z_{aj}^{n}|,|z_{aj}^{n+1}|\bigr\}.
\end{equation}
If $e_{aj}$ denotes the estimated local error, a step passes the error test when
\begin{equation}
 \left[\frac{1}{2N}\sum_{a=1}^{2}\sum_{j=1}^{N}
 \left(\frac{e_{aj}}{s_{aj}}\right)^2\right]^{1/2}\le1.
\end{equation}
An advection-based CFL restriction and checks on intermediate stages additionally constrain the step.

For the stability calculations in Secs.~\ref{sec:statPatternsAndStandWaves} and \ref{sec:relative-absolute}, we use a Fourier pseudospectral discretization of $(\rho-1,c-1)$, retaining modes $|m|\le\lfloor(N-1)/4\rfloor$. Time integration uses fourth-order exponential time differencing (ETDRK4). Stationary profiles are obtained by finding zeros of the semidiscrete right-hand side. Standing waves are obtained by solving the one-period return condition with a temporal phase condition. The branch calculations use reflection-symmetric profiles containing harmonics of the carrier, while the stability calculations admit perturbations in the retained Fourier band, including sidebands. We compute the Jacobians of the semidiscrete right-hand side and of the numerical period map by centered finite differences. The former gives the stationary eigenvalues and the latter the Floquet multipliers $\Lambda$. For a wave of period $T$, the Floquet growth rates are $\ln|\Lambda|/T$. We exclude the neutral modes associated with spatial translation and, for standing waves, temporal phase. The code and numerical settings are provided in Ref.~\cite{zenodolink}.

For the state diagram, Fig.~\ref{fig:statediagram}, an initial broad survey used $N=256$, with $(\varepsilon_{\rm rel},\varepsilon_{\rm abs})=(10^{-8},10^{-10})$. Local refinements and broad-scan extensions used $N=512$ and $(10^{-9},10^{-11})$. For the local refinements, the maximum macro-step was $0.05$ and fields were saved every $0.1$ time units. We assessed sensitivity to spatial resolution and time-integration tolerances at selected reference parameter sets by comparing $N=256$ and $512$ with both tolerance pairs; selected $N=1024$ repeats used the tighter pair. 

The broad survey used eight initial preparations at each parameter point: two releases from reference fields prepared using stationary-pattern and standing-wave seeds, a traveling-wave seed constructed from a complex linear eigenmode, a nearly homogeneous biased state, and four random perturbations of homeostasis. For the random preparations, independent Gaussian perturbations of $\rho-1$ and $y$ were Fourier-filtered and each field was normalized to a root-mean-square amplitude of either $0.02$ or $0.10$, with two random seeds for each amplitude. The biased homogeneous preparation had $\rho=1.10$ and $y=0.10$ before adding small random perturbations. The reference releases, traveling-wave seed, and biased homogeneous preparation included random perturbations with root-mean-square amplitude $10^{-4}$ in each field. The labels of the reference preparations describe their origin, not necessarily the state ultimately reached.

The local refinements used the same four random preparations together with two previously computed reference fields from the corresponding scan center. The local scan in Fig.~\ref{fig:localstates}(a) included one additional saved time-dependent preparation, giving seven preparations per point; the scan in Fig.~\ref{fig:localstates}(b) used six.

\subsection{Automatic state classification}

The classifier uses late-time samples of $(\rho-1,\ln c)$. Small deviations from $(0,0)$ identify homeostasis. A spatially nonuniform profile with negligible temporal variation is classified as stationary. For time-dependent states, candidate periods are estimated from the temporal autocorrelation of the spatial Fourier coefficients and tested by comparing the two fields over the diagnostic window.

For states that recur without a spatial shift, negligible spatial variation identifies a homogeneous oscillation. A dominant oscillatory spatial mode with comparable power in its two counterpropagating components identifies a standing wave, provided that other spatial components contribute little beyond its harmonics. A nonuniform profile whose strongest temporal variation is in the spatial mean is flagged as a breathing pattern. Other recurring profiles receive a generic periodic-pattern label. In the local refinements and survey extensions, we also test for recurrence with a common spatial shift of both fields, fitting the period and shift together and checking the return across all retained Fourier modes.

For the local refinements and survey extensions, an automatic classification requires three successive successful checks. The checks compare the state label, dominant Fourier mode, and powers of the active components across windows, as well as the estimated period for oscillatory states. The quantitative thresholds are given with the code in Ref.~\cite{zenodolink}.

\section{Construction of the cubic coefficients}\label{app:projection}
Here we give the projection formulas used to compute the cubic coefficients in Sec.~\ref{sec:amplitudes}. All quantities are evaluated at the meeting point, with the eigenvector normalization specified there. We work in one spatial dimension and assume that the critical modes are nonresonant.

Writing $\bm z=(u,w)^T$, we first eliminate velocity using force balance. For the quadratic pressure law~\eqref{eq:p}, the velocity consists of a linear contribution $v_1$ and a quadratic contribution $v_2$:
\begin{align}
 v_1&=-(1-\ell^2\partial_x^2)^{-1}\partial_x[(2\beta-\zeta)u-\kappa u_{xx}],\nonumber\\
 v_2&=-\beta(1-\ell^2\partial_x^2)^{-1}\partial_x(u^2).
\end{align}
The terms of degree two and three in the perturbations are
\begin{align}
 N_{2,u}&=-\partial_x(v_2+uv_1)
 +\alpha[u(w_{xx}-w+\chi u)-ww_{xx}],\nonumber\\
 N_{2,w}&=-v_1w_x+\chi uw-w^2,\nonumber\\
 N_{3,u}&=-\partial_x(uv_2)+\alpha(w^2-uw)w_{xx},\nonumber\\
 N_{3,w}&=-v_2w_x.
\end{align}
Here $\bm N_j=(N_{j,u},N_{j,w})^T$. Polarization defines symmetric Fourier interaction maps through $\bm N_2(\bm z)=\mathcal B(\bm z,\bm z)/2$ and $\bm N_3(\bm z)=\mathcal C(\bm z,\bm z,\bm z)/6$. Their wave-number arguments are left implicit: input wave numbers add to give the output wave number.

Let $a$ label a critical mode with wave number $q_a$, temporal eigenvalue $\lambda_a$, and right eigenvector $e_a$. For the stationary mode $\lambda_S=0$, while the two counterpropagating Hopf modes have $\lambda_{H_+}=\lambda_{H_-}=\ii\omega_H$. The conjugate mode $\bar a$ has $(-q_a,\overline{\lambda_a},\overline{e_a})$. The interaction of modes $a$ and $b$ drives a quadratic response at wave number $q_a+q_b$ with time dependence $\exp[(\lambda_a+\lambda_b)t]$. Its coefficient is
\begin{equation}
 W_{ab}=[(\lambda_a+\lambda_b)\mathbb I-L(q_a+q_b)]^{-1}
 \mathcal B(e_a,e_b).
\end{equation}
This inverse is well defined when the forced harmonic is nonresonant. Its response supplies the mean and higher-harmonic corrections that enter the cubic projection. Choose left eigenvectors satisfying $L(q_a)^\dagger p_a=\overline{\lambda_a}p_a$ and $p_a^\dagger e_a=1$, where $\dagger$ denotes the Hermitian transpose. The coefficients multiplying $A_a|A_a|^2$ and $A_a|A_b|^2$, for distinct amplitudes $a$ and $b$, are
\begin{align}
 g_a={}&p_a^\dagger[\tfrac12\mathcal C(e_a,e_a,\bar e_a)
 +\mathcal B(e_a,W_{a\bar a})\nonumber\\
 &\hspace{3em}+\tfrac12\mathcal B(\bar e_a,W_{aa})],\\
 g_{ab}={}&p_a^\dagger[\mathcal C(e_a,e_b,\bar e_b)
 +\mathcal B(e_a,W_{b\bar b})\nonumber\\
 &\hspace{2em}+\mathcal B(e_b,W_{a\bar b})
 +\mathcal B(\bar e_b,W_{ab})].
\end{align}
The terms involving $\mathcal C$ are the direct cubic contributions; those involving $\mathcal B$ account for the feedback of the quadratic response onto a critical mode. In the saturation convention of Eqs.~\eqref{eq:ampS} and \eqref{eq:ampH}, $G_S=-\Re g_S$, $G_H=-\Re g_H$, $G_\times=-\Re g_{H_+H_-}$, $h_S=-\Re g_{SH_+}$, and $h_H=-\Re g_{H_+S}$. The imaginary parts give phase and frequency corrections. Thus the cubic coefficients include nonlinear interactions mediated by the mean and higher harmonics, even though the chosen pressure itself is only quadratic in density.

To compare pressure laws at cubic order, we match their slope and curvature at homeostasis to those of the reference quadratic law. Let $p_2=\Pi_{\rm eff}''(1)$ and $p_3=\Pi_{\rm eff}'''(1)$. With the curvature fixed at $p_2=2\beta$, the third derivative gives an additional contribution to the cubic density term,
\begin{equation}
 \delta N_{3,u}=\frac{p_3}{6}
 (1-\ell^2\partial_x^2)^{-1}\partial_x^2(u^3).
\end{equation}
This term enters $\mathcal C$ in the density equation. For the power-law family, the matched derivatives satisfy $p_3=(m+n-3)p_2-(m-1)(n-1)\Pi_{\rm eff}'(1)$.

\section{Spatial resonance}\label{app:resonance}
The reduction assumes that quadratic products of critical modes do not generate another critical mode. This fails at $q_S=2q_H$: multiplying one Hopf component by the complex conjugate of the counterpropagating component gives a stationary contribution at wave number $2q_H$. The resulting contribution can no longer be eliminated as a damped harmonic.  At resonance, symmetry allows the quadratic terms $\nu A_+\overline{A_-}$, $\gamma A_S A_-$, and $\gamma\overline{A_S}A_+$ in the equations for $\dot A_S$, $\dot A_+$, and $\dot A_-$, respectively. The stationary pattern can scatter one traveling component into the other, while interference of the traveling components directly drives stationary order. Using $x_S=q_S^2$, the resonance condition at the meeting point is
\begin{equation}
 1=\frac{3\kappa_s x_S}{4}
 \frac{2+5\ell^2x_S/4}{(1+\ell^2x_S/4)^2}.
\end{equation}
In the Darcy limit $\ell=0$, it reduces to $k\kappa=4/9$. The reference parameters are nonresonant, so this mechanism does not underlie the bistability studied above. At resonance, however, the additional terms couple the phases and can change the selection problem already at quadratic order. Their existence alone does not establish stable mixed or localized solutions.

\end{document}